\PassOptionsToPackage{section}{placeins}
\documentclass[11pt]{LMA}

\usepackage{physics}      
\usepackage{slashed}
\usepackage{booktabs}
\usepackage{multirow}
\usepackage{xcolor}
\allowdisplaybreaks
\titleformat{\subsubsection}{\itshape}{\thesubsubsection:}{0.5em}{}

\usepackage{bm}
\usepackage{array} 
\usepackage{pdflscape}
\usepackage{enumitem}
\usepackage{tikz} 
\usepackage[compat=1.1.0]{tikz-feynman}
\usetikzlibrary{arrows.meta,positioning}
\usepackage[most]{tcolorbox}

\definecolor{OIblue}{HTML}{0072B2}
\definecolor{OIorange}{HTML}{E69F00}
\definecolor{OIgreen}{HTML}{009E73} 
\definecolor{OIpurple}{HTML}{CC79A7}
\definecolor{OIvermillion}{HTML}{D55E00}

\providecommand{\Tr}{}\renewcommand{\Tr}{\mathrm{Tr}}

\providecommand{\dout}{}\renewcommand{\dout}{d_{\rm out}}
\providecommand{\one}{}\renewcommand{\one}{\mathbb{1}}
\providecommand{\ket}{}\renewcommand{\ket}[1]{|#1\rangle}
\providecommand{\bra}{}\renewcommand{\bra}[1]{\langle #1|}
\providecommand{\ketbra}{}\renewcommand{\ketbra}[2]{|#1\rangle\langle #2|} 
\providecommand{\rin}{}\renewcommand{\rin}{\rho_{\rm in}}
\providecommand{\rmix}{}\renewcommand{\rmix}{\rho_{\rm in}^{\rm mix}}
\providecommand{\Ix}{}\renewcommand{\Ix}{\mathcal{I}_x}
\providecommand{\Choi}{}\renewcommand{\Choi}{\widetilde{\mathcal{I}}_x}

\providecommand{\din}{}\renewcommand{\din}{d_{\rm in}}
\providecommand{\up}{}\renewcommand{\up}{{\uparrow}}
\providecommand{\dn}{}\renewcommand{\dn}{{\downarrow}}

\newtcolorbox{keybox}[1]{colback=blue!3,colframe=blue!45!black,fonttitle=\bfseries,title=#1,boxrule=0.6pt,arc=1mm}
\newtcolorbox{usesbox}{colback=green!3,colframe=green!40!black,boxrule=0.5pt,arc=1mm,left=1mm,right=1mm,top=0.5mm,bottom=0.5mm}

\numberwithin{equation}{section}
\numberwithin{table}{section}
\numberwithin{figure}{section}

\begin{document}

\title{Quantum process tomography of $e^+e^-\to\tau^+\tau^-$ with polarized beams}

\author[a]{Clelia Altomonte
\thanks{clelia.altomonte@kbfi.ee}
}

\author[a]{Kristjan Kannike
\thanks{kristjan.kannike@cern.ch}
}

\author[a]{Niko Koivunen
\thanks{niko.koivunen@kbfi.ee}
}

\author[a b]{Luca Marzola
\thanks{luca.marzola@cern.ch}
}

\author[a]{Daniele Rizzo
\thanks{daniele.rizzo@kbfi.ee}
}

\affil[a]{\KBFI}

\affil[b]{Institute of Computer Science, University of Tartu, Narva mnt 18,  51009 Tartu, Estonia}

\date{\today}
\maketitle

\begin{abstract}
\noindent
A scattering process can be studied as a quantum channel, a map from the spin state of the incoming particles to that of the outgoing
ones, fully described by its Choi matrix. We show how the Choi matrix of $e^+e^-\to\tau^+\tau^-$ is reconstructed from the spin state tomography
of the $\tau$ pair, repeated for 16 settings of the beam polarizations, and how the measured states must be normalized to combine them. We
compute the Choi matrix in closed form for photon exchange and for the full electroweak process. The $\gamma$--$Z$ interference is much more
visible in the Choi matrix than in the rate, and about half of it lies in blocks reached only with transverse beam polarization. New physics,
described by effective operators, follows the same pattern: scalar operators appear at linear order only with transverse polarization, and
dipole operators enter without the $m_\tau/\sqrt s$ suppression they have in the rate. Integrated over the scattering angle, the Choi matrix
is a fictitious state, an average of the pure maps at each angle in event-dependent bases. Compared with the fixed-angle matrices, the
average reduces the entanglement of the process but, as the quantum Fisher information shows, keeps almost all the information on
new-physics couplings.
\end{abstract}

\newpage
\tableofcontents
\newpage

\section{Introduction}
\label{sec:intro}

Spin correlations of particles produced at collider experiments can be studied  with the formalism of quantum information theory. Entanglement, Bell nonlocality and other quantum resources have been investigated in several systems~\cite{Barr:2021zcp,Barr:2022wyq,Aguilar-Saavedra:2022wam,Ashby-Pickering:2022umy,Fabbrichesi:2023cev,Fabbrichesi:2023jep,Morales:2023gow,Aoude:2023hxv,Bernal:2023ruk,Bi:2023uop,Altakach:2022ywa,Gabrielli:2026tnl,Fabbrichesi:2025ifv,Fabbrichesi:2025rsg,Fabbrichesi:2025aqp,Fabbrichesi:2025ywl,Fabbrichesi:2025igr,Fabbrichesi:2025zpw,Fabbrichesi:2026jvm,Fabbrichesi:2026gxd,QH} including top-quark pairs~\cite{Afik:2020onf,Fabbrichesi:2021npl,Severi:2021cnj,AfikdeNova:2022,Aoude:2022imd,Aguilar-Saavedra:2022uye,Fabbrichesi:2022ovb,Afik:2022dgh,Dong:2023xiw,Han:2023fci,Maltoni:2024tul,Maltoni:2024csn,White:2024nuc,Fabbrichesi:2025psr} (see Refs.~\cite{Barr:2024djo,Afik:2025ejh} for reviews). Entanglement has also been experimentally observed by the ATLAS and CMS Collaborations~\cite{ATLAS:2023fsd,CMS:2024pts} using top-quark pairs, and, together with Bell nonlocality, identified in the data pertaining to $B$ meson and charmonium decays~\cite{Fabbrichesi:2023idl,Gabrielli:2024kbz,Fabbrichesi:2024rec}. A particularly promising experimental platform for this kind of study is offered by $\tau$ leptons, which allow a precise reconstruction of their spin state at current~\cite{Ehataht:2023zzt,Fabbrichesi:2024xtq} and future lepton colliders~\cite{FM} in a large share of their subsequent decays. 

In this work we take a further step in this line of research, and use $\tau$ leptons to study spin correlations across the whole pair-creation process. By repeating the state tomography of the created $\tau$-lepton pair for a complete set of beam polarizations, we aim to reconstruct the quantum channel that maps the beam spins to the $\tau$ spins through a procedure dubbed 
\textit{quantum process tomography}, originally proposed for collider experiments in Ref.~\cite{ABEHS}. Quantum process tomography tests the linearity and complete positivity of quantum mechanics at high energy~\cite{Eckstein:2021pgm}, and gives direct access to the structure of the underlying interaction, thereby fully characterizing it.  

In more detail, when analyzing spin correlations in the process $e^+e^-\to\tau^+\tau^-$, the input is the spin state $\rin$ of the two beams and the output the spin state of the $\tau$ pair. Both are two-qubit systems with dimension $\din=\dout=4$, hence the complete map is specified by 16 operators, the images of a basis of the input operators, which relate every possible input state to the corresponding output. When the events are selected in a region $x$ of the $\tau$ phase space, the process is a linear, completely positive map $\Ix$ from input to (unnormalized) output: a \emph{quantum instrument}~\cite{Kraus:1983,Davies:1970,ABEHS}.

A linear map is fixed by its action on a basis, and on the input space the 16 operators $\ketbra IJ$, with
$I,J\in\{\up\up,\up\dn,\dn\up,\dn\dn\}$, form a complete basis. The Choi matrix collects their images into one $16\times16$ matrix
on the input $\otimes$ output basis~\cite{Choi:1975,Jamiolkowski:1972}, given below in $4\times4$ block form:
\begin{equation}
\begin{aligned}
  \Choi&=\frac1{\din}\sum_{I,J}\ketbra IJ\otimes\Ix\big(\ketbra IJ\big)\\
  &=\frac14\begin{pmatrix}
    \Ix(\ketbra{\up\up}{\up\up}) & \Ix(\ketbra{\up\up}{\up\dn}) & \Ix(\ketbra{\up\up}{\dn\up}) & \Ix(\ketbra{\up\up}{\dn\dn})\\
    \Ix(\ketbra{\up\dn}{\up\up}) & \Ix(\ketbra{\up\dn}{\up\dn}) & \Ix(\ketbra{\up\dn}{\dn\up}) & \Ix(\ketbra{\up\dn}{\dn\dn})\\
    \Ix(\ketbra{\dn\up}{\up\up}) & \Ix(\ketbra{\dn\up}{\up\dn}) & \Ix(\ketbra{\dn\up}{\dn\up}) & \Ix(\ketbra{\dn\up}{\dn\dn})\\
    \Ix(\ketbra{\dn\dn}{\up\up}) & \Ix(\ketbra{\dn\dn}{\up\dn}) & \Ix(\ketbra{\dn\dn}{\dn\up}) & \Ix(\ketbra{\dn\dn}{\dn\dn})
  \end{pmatrix}.
\end{aligned}
  \label{eq:choidef}
\end{equation}
Each entry is itself a $4\times4$ matrix which represents the output operator of the $\tau$ pair obtained for the specified input operator $\ketbra IJ$.\footnote{The diagonal
blocks ($I=J$), $\Ix(\ketbra II)$, are the (unnormalized) $\tau$-pair spin states produced by the beam states $\ket I$, e.g.\
$\ket{\up\up}=e^-_Re^+_L$, and their traces are the corresponding rates. The off-diagonal blocks ($I\ne J$) are the part of the output due to the
coherence between $\ket I$ and $\ket J$, i.e.\ to the interference of the amplitudes from the two beam states.}
The output for any beam state $\rin=\sum_{I,J}\rho_{IJ}\ketbra IJ$ thus follows by linearity, $\Ix(\rin)=\sum_{I,J}\rho_{IJ}\,\Ix(\ketbra IJ)$.
The factor $1/\din$ gives $\Choi$ unit trace for a trace-preserving map, and Choi's theorem states that the map is completely positive if and
only if $\Choi\ge0$~\cite{Choi:1975}.

Equation~\eqref{eq:choidef} shows that the Choi matrix is an operator on input $\otimes$ output space, positive for a completely positive map: once
normalized, it is a state of four qubits, two for the incoming beams and two for the produced $\tau$ pair. Every map gives such a state, and from the state the map is recovered as $\Ix(\rho)=\din\Tr_{\rm in}\big[(\rho^T\otimes\one)\,\Choi\big]$. This one-to-one correspondence, the Choi--Jamio\l kowski
isomorphism~\cite{Choi:1975,Jamiolkowski:1972}, can be used to recast questions about a process into questions about a state, to which the tools of state
tomography and entanglement theory apply~\cite{NielsenChuang,Watrous:2018,Holevo:2012,Khatri:2020}. 

Since it describes the whole process, the Choi matrix gives tests of complete positivity ($\Choi\ge0$)~\cite{Choi:1975} and of linearity, and it turns structural properties of the process into conditions on $\Choi$. These include its rank (the number of Kraus operators)~\cite{Choi:1975}, whether the process transmits coherence between beam states, and whether it acts independently on the two particle lines~\cite{Cirac:2001,Rains:2001}. Clearly the Choi matrix can also give the $\tau$-pair state for any beam polarization, with the unpolarized result being simply the marginal $\Tr_{\rm in}\Choi$. Distances between processes, for instance between data and a model, follow from the diamond norm~\cite{Kitaev:1997,Watrous:2009} or the process fidelity~\cite{Gilchrist:2005}, and can be used to investigate potential new-physics effects. In this regard, because it is bilinear in the amplitudes, $\Choi$ separates the interference between diagrams and the new-physics contributions. The process does not transmit coherence if all the off-diagonal blocks of $\Choi$ vanish, whereas a separable $\Choi$, i.e.\ an entanglement-breaking map~\cite{Horodecki:2003}, means only that the process breaks entanglement: it can still transmit coherence. We leave a systematic study of these properties, beyond the rank and the entanglement of the examples discussed, to future work. The focus of this paper is the computation of the Choi matrix describing the $e^+e^-\to\tau^+\tau^-$ process, and its assessment as a potential tool to discriminate interference effects between the Standard Model (SM) and new physics, as well as between the SM diagrams themselves.

The paper is organized as follows. Section~\ref{sec:method} presents the method: state tomography of the $\tau$ pair for 16 beam polarizations~\cite{FM}, normalization by the
measured rates, and linear inversion to the Choi matrix~\cite{ABEHS}. Section~\ref{sec:taus} gives the Choi matrix of $\tau$-pair production:
within quantum electrodynamics (QED) (Section~\ref{sec:qed}), the electroweak process with its $\gamma$--$Z$ interference (Section~\ref{sec:interference}), and, in Section~\ref{sec:smeft}, the contributions
of new physics through operators of the SM effective field theory (SMEFT). Section~\ref{sec:fixed} studies the nonlinear properties of the Choi matrix, its entanglement and its quantum Fisher information, after clarifying the difference between the fictitious states obtained by averaging over the scattering angle and the states at fixed angle. Section~\ref{sec:conclusions} contains our conclusions, and the appendices collect the details of the QED computation and the
uncertainties. The entanglement of the pure maps at fixed angle is organized by an exact sum rule, which relates the input--output entanglement, the entanglement of the $\tau$ pair and its polarization, and whose violation signals new physics. It is derived and discussed in a companion paper~\cite{ChoiShort}.

\section{Method}
\label{sec:method}

This section shows how the Choi matrix of $e^+e^-\to\tau^+\tau^-$ is obtained from the $\tau$-pair spin tomography~\cite{Ehataht:2023zzt,Fabbrichesi:2024xtq, FM}, repeated for a
tomographically complete set of beam polarizations and combined by the linear inversion of Ref.~\cite{ABEHS}.

\begin{center}
\resizebox{\linewidth}{!}{%
\begin{tikzpicture}[
  box/.style={draw,rounded corners=2pt,align=center,minimum height=1.45cm,text width=4.3cm,font=\small,fill=#1},
  arr/.style={-{Latex[length=2.2mm]},thick}]
\node[box=gray!10] (runs) {\textbf{16 polarized runs}\\ $\rin^{(a,b)}=\eta_a\otimes\bar\eta_b$\\ $a,b\in\{+,-,\mathbf m,\mathbf n\}$};
\node[box=blue!8,right=0.55cm of runs] (tomo) {\textbf{Step 1: tomography}\\ shape $\to\hat\rho_x^{(a,b)}$\\ yield $\to\hat\sigma_x^{(a,b)}$};
\node[box=orange!12,right=0.55cm of tomo] (norm) {\textbf{Step 2: normalize}\\ $\hat\varrho_x^{(a,b)}=\dfrac{\hat\sigma_x^{(a,b)}}{\mathcal N}\,\hat\rho_x^{(a,b)}$};
\node[box=green!10,right=0.55cm of norm] (inv) {\textbf{Step 3: invert}\\ $\Choi=\frac14\sum\ketbra{I}{J}$\\ $\otimes\,\Ix(\ketbra{I}{J})$};
\draw[arr] (runs) -- (tomo);
\draw[arr] (tomo) -- (norm);
\draw[arr] (norm) -- (inv);
\end{tikzpicture}}
\end{center}

The diagram above gives a brief summary of the tomographic procedure, which entails the steps explained below in isolation with the conventions of Appendix~\ref{sec:conventions}. Steps~1 and~3 are fixed by the physics and by linear algebra. The only choice is the normalization in Step~2, needed because a tomographic state has unit trace while the inversion of Step~3 combines runs with their relative rates.

From here on a hat marks a quantity computed from data, i.e.\ an estimator, and the same symbol without a hat is the true quantity it
estimates. The symbol $\mathbb E[\cdot]$ denotes the expectation value, the average over many repetitions of the experiment, whereas averages over the events of one
data set are written as explicit sums. The theoretical results of Section~\ref{sec:taus} are true quantities and carry no hats.

Each beam is prepared in one of four spin states $\eta(q,a)$, with $a\in\{+,-,\mathbf m,\mathbf n\}$: longitudinal polarization along ($+$) or
against ($-$) the $e^-$ direction and $\mathbf m$, $\mathbf n$ are two general directions,
$\ket{\mathbf m}=\zeta_\up\ket\up+\zeta_\dn\ket\dn$ and $\ket{\mathbf n}=\omega_\up\ket\up+\omega_\dn\ket\dn$, whose projections on the plane transverse to the beam must be nonzero and not parallel or antiparallel. We denote by $q$ the degree of polarization, and the spin of each beam is quantized along the $e^-$ direction, with basis $\{\ket\up,\ket\dn\}$, so that, for instance: 
\begin{equation}
  \eta(1,+)=\ketbra{\up}{\up}=\begin{pmatrix}1&0\\0&0\end{pmatrix},\qquad
  \eta(1,-)=\ketbra{\dn}{\dn}=\begin{pmatrix}0&0\\0&1\end{pmatrix},\qquad
  \eta(1,\mathbf m)=\ketbra{\mathbf m}{\mathbf m}.
\end{equation}
The two-beam basis states are $\ket{I}=\ket i_{e^-}\otimes\ket j_{e^+}$, with $I\in\{\up\up,\up\dn,\dn\up,\dn\dn\}$ and $i,j\in\{\up,\dn\}$.

\subsection{Step 1 -- state tomography for each beam polarization}
\label{sec:step1}

A \emph{run} $(a,b)$ is the data taken with the electron in state
$a$ and the positron in state $b$. The 16 products $\rin^{(a,b)}=\eta(q,a)\otimes\eta(\bar q,b)$ span the space of beam spin states.

Events are selected in a kinematic bin $x$, a region in $\cos\Theta$ and in the azimuth $\phi$ of the production plane. In run $(a,b)$ the
$\tau$-pair spin state of the bin is the rate-weighted average of the state $\rho(\Omega)$ at each solid angle $\Omega=(\Theta,\phi)$ in the
bin,
\begin{equation}
  \rho_x^{(a,b)}=\frac{1}{\sigma_x}\int_x d\Omega\,\frac{d\sigma}{d\Omega}\,\rho(\Omega)
  =\frac14\Big[\one\otimes\one+B^-_i\,\sigma_i\otimes\one+B^+_j\,\one\otimes\sigma_j+C_{ij}\,\sigma_i\otimes\sigma_j\Big],
  \label{eq:rho}
\end{equation}
where $d\sigma/d\Omega$ and $\sigma_x=\sigma_x(\rin^{(a,b)})$ are the differential and bin cross sections for the beam state of the run, and $\rho(\Omega)$
is expressed in the triad of Appendix~\ref{sec:conventions}. The polarizations $B^\pm_i$ and correlations $C_{ij}$ are the
true parameters of the run. Since the triad changes from event to event, $\rho_x^{(a,b)}$ is a \emph{fictitious} state for a bin of finite
width in $\Omega$, an average of states written in different bases, which tends to the physical state as the bin shrinks to a single angle. In
Sections~\ref{sec:method} and~\ref{sec:taus} we use such averaged states, for which every linear statement is exact. Section~\ref{sec:fixed} gives the
details and the fixed-angle results.

Consider, for instance, the decays $\tau^\pm\to\pi^\pm\nu$, and let $c^\pm_i$ be the cosine between the pion direction in the $\tau^\pm$ rest frame and the axis $\hat\imath$ of the
triad, and $\kappa_-=+1$, $\kappa_+=-1$ the analyzing powers of the $\pi\nu$ channel~\cite{FM}. For each event $e$,
\begin{equation}
  \hat B^\pm_{e,i}=\frac{3}{\kappa_\pm}\,c^\pm_i,\qquad
  \hat C_{e,ij}=\frac{9}{\kappa_-\kappa_+}\,c^-_ic^+_j=-9\,c^-_ic^+_j ,
  \qquad
  \mathbb E\big[\hat B^\pm_{e,i}\big]=B^\pm_i,\quad\mathbb E\big[\hat C_{e,ij}\big]=C_{ij},
  \label{eq:moments}
\end{equation}
where the expectation is over the events of the run in bin $x$. Inserting the single-event estimators in Eq.~\eqref{eq:rho} defines
\begin{equation}
  \hat\rho_e=\frac14\Big[\one\otimes\one+\hat B^-_{e,i}\,\sigma_i\otimes\one+\hat B^+_{e,j}\,\one\otimes\sigma_j+\hat C_{e,ij}\,\sigma_i\otimes\sigma_j\Big],
  \qquad\mathbb E[\hat\rho_e]=\rho_x^{(a,b)} .
\end{equation}
A single-event $\hat\rho_e$ does not yield a physical state, since it can have negative eigenvalues, but the average over many events allows for the tomographic reconstruction of the state.

Let then $N_x$ be the number of events selected in the bin $x$ of the run $(a,b)$. The reconstructed state and the measured cross section are
\begin{equation}
  \hat\rho_x^{(a,b)}=\frac1{N_x}\sum_{e\in x}\hat\rho_e ,\qquad
  \hat\sigma_x^{(a,b)}=\frac{N_x}{\mathcal L_{ab}\,\epsilon\,\mathrm{BR}^2},
\end{equation}
where $\mathcal L_{ab}$ is the integrated luminosity of the run, $\epsilon$ the selection efficiency, and
$\mathrm{BR}=\mathcal B(\tau\to\pi\nu)=(10.82\pm0.05)\%$~\cite{PDG} the branching ratio (BR) of $\tau\to\pi\nu$, squared because both $\tau$ leptons decay in this channel. The decay
distributions give the \emph{shape} of the spin state but not its \emph{trace}, i.e.\ how often the pair is produced, so we keep the
\emph{rate-weighted state}
\begin{equation}
  \hat R_x^{(a,b)}=\hat\sigma_x^{(a,b)}\,\hat\rho_x^{(a,b)}=\frac{1}{\mathcal L_{ab}\,\epsilon\,\mathrm{BR}^2}\sum_{e\in x}\hat\rho_e ,
  \label{eq:R}
\end{equation}
which has units of cross section. It estimates without bias the true rate-weighted state,
\begin{equation}
  \mathbb E\big[\hat R_x^{(a,b)}\big]=R_x^{(a,b)}\equiv\sigma_x\big(\rin^{(a,b)}\big)\,\rho_x^{(a,b)} ,
  \label{eq:Rmean}
\end{equation}
since the expected number of events is $\mathcal L_{ab}\epsilon\,\mathrm{BR}^2\sigma_x$ and each contributes $\rho_x$ on average. Even when
the acceptance depends on the spins, $\hat R_x$ stays linear in the input, since it is linear in the event counts. It is unbiased, however, only if the acceptance and the efficiency do not depend on the pion directions in the $\tau$ rest frames, and the same holds for $\hat B$ and $\hat C$ in Eq.~\eqref{eq:moments}: otherwise the estimators must be corrected for these dependences.

\subsection{Step 2 -- normalization, the general structure}
\label{sec:step2}

The \emph{instrument output} for run $(a,b)$ and its estimate are
\begin{equation}
  \varrho_x^{(a,b)}=\frac{R_x^{(a,b)}}{\mathcal N}
  =\frac{\sigma_x(\rin^{(a,b)})}{\mathcal N}\,\rho_x^{(a,b)} ,
  \qquad
  \Tr\varrho_x^{(a,b)}=\frac{\sigma_x(\rin^{(a,b)})}{\mathcal N},
  \qquad
  \hat\varrho_x^{(a,b)}=\frac{\hat R_x^{(a,b)}}{\mathcal N}.
  \label{eq:varrho}
\end{equation}
In a strict $S$-matrix treatment, the trace of the output (the probability of the corresponding outcome) carries a formally vanishing factor which the
normalization replaces by a finite constant $\mathcal N$. This preserves linearity and complete positivity, but whether the map stays trace
non-increasing depends on $\mathcal N$. The reference choice, used by Ref.~\cite{ABEHS}, is
\begin{equation}
  \mathcal N=\sigma_N\equiv\sigma_x(\rmix),\qquad \rmix=\tfrac14\,\one\otimes\one ,
  \label{eq:sigmaN}
\end{equation}
the cross section in bin $x$ for unpolarized beams. We call this choice the \emph{process normalization}, for which the Choi matrix of each bin has unit trace,
$\Tr\Choi=\Tr\Ix(\rmix)=\sigma_x(\rmix)/\mathcal N=1$. In the reconstruction $\sigma_N$ is estimated as the average of $\Tr\hat R_x$ over the
four longitudinal runs, since $\frac12[\eta(q,+)+\eta(q,-)]=\frac12 \one$ for any $q$.

In the following we make use of two normalizations, chosen for different purposes. The first is the process normalization, $\mathcal N=\sigma_N$ of the process itself, which gives unit trace and needs only relative luminosities. It is used for the reconstruction process (Section~\ref{sec:method}) and for the derivation of the QED and electroweak Choi matrices (Sections~\ref{sec:qed} and~\ref{sec:interference}). The second is the \emph{fixed SM normalization},
$\mathcal N=\sigma_N^{\rm SM}$, set by the SM value of the cross section, which needs absolute luminosity, efficiency and BR, and is used for new-physics analyses (Section~\ref{sec:smeft}). The difference matters when contributions are separated: the \emph{decomposition of one matrix} into the squares and
interference terms of its diagrams, e.g.\ $\mathcal M=\mathcal M_\gamma+\mathcal M_Z$, is exact for any normalization since every term is divided by
the same number. An \emph{exact split} when a coupling varies, $\mathcal M=\mathcal M_{\rm SM}+\epsilon\,\mathcal M_{\rm new}$, gives instead
$\widetilde{\mathcal I}_x(\epsilon)=J_0+\epsilon J_1+\epsilon^2J_2$ with fixed $J_k$ (Section~\ref{sec:smeft}, Eq.~\eqref{eq:smeftsplit}), and a
change of the rate appears in the trace, $\Tr\widetilde{\mathcal I}_x=\sigma_N(\epsilon)/\mathcal N$. This requires a normalization that does not
depend on $\epsilon$, such as the fixed SM normalization. Importantly, with the process normalization the trace is fixed to one and such a change of the rate would elude the tomographic reconstruction of the process. Clearly, in the absence of new-physics effects, the two normalizations coincide.

\subsection{Step 3 -- inversion to the Choi matrix}
\label{sec:step3}

In a block $\Ix(\ketbra{I}{J})=\Ix(\ketbra{ij}{kl})$, with $\ket I=\ket{ij}$ and $\ket J=\ket{kl}$, $i$ and $k$ are the electron spin, $j$ and
$l$ the positron one. As mentioned before, the electron state of a run is labeled by $a$ and the positron state by $b$, with $a,b\in\{+,-,\mathbf m,\mathbf n\}$. Ref.~\cite{ABEHS} takes $\mathbf m=x$ and $\mathbf n=y$, and a bar denotes the properties of the positron. A beam polarized to degree $q$ along $\mathbf m$ is then a statistical mixture: with probability $q$ the spin of a particle is along $\mathbf m$, and
with probability $1-q$ it is unpolarized, described by $\one/2$. Its density matrix is
$\eta(q,\mathbf m)=q\ketbra{\mathbf m}{\mathbf m}+(1-q)\one/2$. In the basis $\{\ket\up,\ket\dn\}$, with entries
$\eta_{a}^{ik}=\bra i\eta_a\ket k$,
\begin{equation}
  \eta(q,\pm)=\frac12\begin{pmatrix}1\pm q&0\\0&1\mp q\end{pmatrix},\qquad
  \eta(q_{\mathbf m},\mathbf m)=\begin{pmatrix}q_{\mathbf m}|\zeta_\up|^2+\frac{1-q_{\mathbf m}}2&q_{\mathbf m}\zeta_\up\zeta_\dn^*\\[2pt]
  q_{\mathbf m}\zeta_\up^*\zeta_\dn&q_{\mathbf m}|\zeta_\dn|^2+\frac{1-q_{\mathbf m}}2\end{pmatrix},
  \label{eq:Ccoef}
\end{equation}
and in the same way for $\mathbf n$, with degree $q_{\mathbf n}$, and for the positron, with entries $\bar\eta_{b}^{jl}$.\footnote{This is the
decomposition of Eqs.~(47)--(48) and Appendix~A of Ref.~\cite{ABEHS}.} The diagonal entries are the probabilities of finding the spin up or down,
whereas the off-diagonal entries are the coherence between the two, nonzero only if the polarization has a transverse component.\footnote{\label{fn:transverse}For
a direction perpendicular to the beam, at azimuth $\psi$ around the beam axis measured from the transverse axis $x$ of Appendix~\ref{sec:conventions},
$\ket{\mathbf m}=(\ket\up+e^{i\psi_{\mathbf m}}\ket\dn)/\sqrt2$, i.e.\ $\zeta_\up=1/\sqrt2$ and $\zeta_\dn=e^{i\psi_{\mathbf m}}/\sqrt2$, and
\begin{equation}
  \eta(q_{\mathbf m},\mathbf m)=\frac12\mqty(1&q_{\mathbf m}e^{-i\psi_{\mathbf m}}\\ q_{\mathbf m}e^{i\psi_{\mathbf m}}&1) \nonumber.
\end{equation}
The direction of the transverse polarization therefore enters only through the phase of the coherences: $\psi=0$ gives $x$ and $\psi=\pi/2$ gives
$y$. The azimuth $\psi$ of the polarization should not be confused with the azimuth $\phi$ of the production plane (Eq.~\eqref{eq:azimuth}). The former is measured about the quantization axis, the $e^-$ direction $-\hat z$, whereas the latter is measured about $+\hat z$ (Appendix~\ref{sec:conventions}).} The
degree may depend on the direction, and the longitudinal degrees are $q$ and $\bar q$.

The two beams are uncorrelated, so the input of run $(a,b)$ is the product $\eta_a\otimes\bar\eta_b=\sum \eta_{a}^{ik}\bar\eta_{b}^{jl}\ketbra{ij}{kl}$.
Since the map is linear, the output of the run is the same weighted sum of the 16 unknown blocks,
\begin{equation}
  \varrho_x^{(a,b)}=\sum_{i,j,k,l}\eta_{a}^{ik}\,\bar\eta_{b}^{jl}\;\Ix\big(\ketbra{ij}{kl}\big),
  \label{eq:runexpansion}
\end{equation}
with weights fixed by the beam polarizations. The reconstruction solves these 16 linear relations for the blocks. Equation~\eqref{eq:runexpansion}
holds for the true outputs, whereas in practice the measured outputs $\hat\varrho_x^{(a,b)}=\hat R_x^{(a,b)}/\mathcal N$ are inserted in its solution,
which gives the estimated blocks and the estimated Choi matrix $\hat{\widetilde{\mathcal I}}_x$. The equations can be solved a few unknowns at a
time, class by class.

The Choi matrix is Hermitian and therefore has $16^2=256$ real parameters. Each setting gives one Hermitian $4\times4$ output, i.e.\ 16 real
numbers, hence at least $\din^2=16$ settings are needed for a reconstruction that assumes nothing about the process. The 16 blocks
$\Ix(\ketbra{ij}{kl})$ fall into four classes of four blocks each (Figure~\ref{fig:choiblocks}), depending on whether the input operator
is diagonal in the spin of each beam. The \emph{diagonal blocks} are diagonal in both ($i=k$, $j=l$), and are the outputs for definite beam
spins. The \emph{positron coherences} are diagonal in the electron spin only ($i=k$, $j\ne l$) and the \emph{electron coherences} in the
positron spin only ($i\ne k$, $j=l$): we refer to these two classes together as the \emph{one-beam coherences}. The \emph{two-beam coherences}
are diagonal in neither ($i\ne k$, $j\ne l$), and contain $\Ix(\ketbra{\up\up}{\dn\dn})$, which with its conjugate is the only off-diagonal
block that does not vanish in the SM. Since the map preserves Hermiticity, the 12 off-diagonal blocks form 6 conjugate pairs,
$\Ix(\ketbra{kl}{ij})=\Ix(\ketbra{ij}{kl})^\dagger$.

\begin{figure}[ht]
\centering
\begin{tikzpicture}[x=2.55cm,y=0.95cm,
  cell/.style={draw=black!60,minimum width=2.55cm,minimum height=0.95cm,inner sep=0pt,font=\footnotesize}]
\newcommand{\blab}[1]{\ifcase#1 \up\up\or\up\dn\or\dn\up\or\dn\dn\fi}
\foreach \i in {0,1,2,3}{
  \foreach \j in {0,1,2,3}{
    \pgfmathtruncatemacro{\fa}{floor(\i/2)==floor(\j/2) ? 0 : 1}
    \pgfmathtruncatemacro{\fb}{mod(\i,2)==mod(\j,2) ? 0 : 1}
    \pgfmathtruncatemacro{\cls}{2*\fa+\fb}
    \ifcase\cls \def\col{OIblue!35}\or \def\col{OIorange!45}\or \def\col{OIgreen!40}\or \def\col{OIpurple!45}\fi
    \node[cell,fill=\col] at (\j,-\i) {$\mathcal I_x\big(|\blab{\i}\rangle\langle\blab{\j}|\big)$};
  }}
\foreach \i/\j in {0/0,0/3,3/0,3/3} \draw[line width=2.2pt,black] (\j-0.5,-\i-0.5) rectangle (\j+0.5,-\i+0.5);
\draw[thick] (-0.5,0.5) -- (-0.58,0.5) -- (-0.58,-3.5) -- (-0.5,-3.5);
\draw[thick] (3.5,0.5) -- (3.58,0.5) -- (3.58,-3.5) -- (3.5,-3.5);
\node at (-0.9,-1.5) {$\widetilde{\mathcal I}_x=\dfrac14$};
\begin{scope}[shift={(-0.3,-4.25)},font=\footnotesize]
\node[draw=black!60,fill=OIblue!35,minimum width=0.4cm,minimum height=0.3cm] at (0,0) {};
\node[anchor=west] at (0.12,0) {diagonal blocks: settings $(\pm,\pm)$};
\node[draw=black!60,fill=OIorange!45,minimum width=0.4cm,minimum height=0.3cm] at (0,-0.45) {};
\node[anchor=west] at (0.12,-0.45) {positron coherences: settings $(\pm,\bar{\mathbf m})$, $(\pm,\bar{\mathbf n})$, together with the diagonal ones};
\node[draw=black!60,fill=OIgreen!40,minimum width=0.4cm,minimum height=0.3cm] at (0,-0.9) {};
\node[anchor=west] at (0.12,-0.9) {electron coherences: settings $(\mathbf m,\pm)$, $(\mathbf n,\pm)$, together with the diagonal ones};
\node[draw=black!60,fill=OIpurple!45,minimum width=0.4cm,minimum height=0.3cm] at (0,-1.35) {};
\node[anchor=west] at (0.12,-1.35) {two-beam coherences: all 16 settings};
\draw[line width=2.2pt,black] (-0.12,-1.95) rectangle (0.12,-1.65);
\node[anchor=west] at (0.18,-1.8) {nonzero at tree level in the SM, photon and $Z$ boson exchange (massless electrons)};
\end{scope}
\end{tikzpicture}
\caption{Structure of the Choi matrix in the input basis $\{\ket{\up\up},\ket{\up\dn},\ket{\dn\up},\ket{\dn\dn}\}$, valid for any normalization.
The color of each $4\times4$ block gives its class and the beam settings that determine it. The thick frames mark the four
blocks that survive at tree level in the SM, for photon exchange (QED) and for $Z$ boson exchange alike, since both couple to the electron
through a vector or axial-vector current. The other twelve vanish by helicity conservation for massless electrons~\cite{ABEHS}. With transverse
beam axes fixed in the laboratory and integration over the full azimuth, the two coherence blocks also average to zero (Eq.~\eqref{eq:azimuth}).}
\label{fig:choiblocks}
\end{figure}

\subsubsection{Step 3a -- diagonal blocks}
In the four longitudinal settings $(\pm,\pm)$ the inputs are diagonal, and Eq.~\eqref{eq:runexpansion} involves only the four diagonal blocks:
\begin{equation}
  \begin{pmatrix}\varrho_x^{(+,+)}\\ \varrho_x^{(+,-)}\\ \varrho_x^{(-,+)}\\ \varrho_x^{(-,-)}\end{pmatrix}
  =\big(D_q\otimes D_{\bar q}\big)
  \begin{pmatrix}\Ix(\ketbra{\up\up}{\up\up})\\ \Ix(\ketbra{\up\dn}{\up\dn})\\ \Ix(\ketbra{\dn\up}{\dn\up})\\ \Ix(\ketbra{\dn\dn}{\dn\dn})\end{pmatrix},
  \label{eq:diag}
\end{equation}
where $D_q$ is the \emph{population matrix} of the longitudinal states, $(D_q)_{ai}=\eta_a^{ii}$, the
probability of spin $i$ in setting $a$: $D_q=\frac12\begin{pmatrix}1+q&1-q\\1-q&1+q\end{pmatrix}$ (rows: settings $+,-$, columns: spins
$\up,\dn$). Its inverse gives the diagonal blocks,\footnote{This reproduces Eq.~(56) of Ref.~\cite{ABEHS}. For $q=\bar q=1$ each run gives one
diagonal block directly.}
\begin{equation}
  \Ix\big(\ketbra{ij}{ij}\big)=\sum_{a,b=\pm}\big(D_q^{-1}\big)_{ia}\big(D_{\bar q}^{-1}\big)_{jb}\,\varrho_x^{(a,b)},
  \qquad
  D_q^{-1}=\frac1{2q}\begin{pmatrix}1+q&-(1-q)\\-(1-q)&1+q\end{pmatrix}.
\end{equation}

The remaining blocks follow from small linear systems, solved class by class after subtracting the blocks already known.

\subsubsection{Step 3b -- positron coherences}
The longitudinal electron settings, combined with $D_q^{-1}$, select the electron spin $i$,
$\varrho_x^{(i,b)}=\sum_{a=\pm}(D_q^{-1})_{ia}\,\varrho_x^{(a,b)}$. Subtracting the known diagonal blocks,
$\Delta_x^{(i,b)}=\varrho_x^{(i,b)}-\sum_j\bar\eta_b^{jj}\,\Ix(\ketbra{ij}{ij})$, the two non-longitudinal positron settings give
\begin{equation}
  \begin{pmatrix}\Delta_x^{(i,\bar{\mathbf m})}\\[2pt] \Delta_x^{(i,\bar{\mathbf n})}\end{pmatrix}
  =\bar V\begin{pmatrix}\Ix(\ketbra{i\up}{i\dn})\\[2pt]\Ix(\ketbra{i\dn}{i\up})\end{pmatrix},
  \qquad
  \bar V=\begin{pmatrix}\bar\eta_{\bar{\mathbf m}}^{\up\dn}&\bar\eta_{\bar{\mathbf m}}^{\dn\up}\\[2pt] \bar\eta_{\bar{\mathbf n}}^{\up\dn}&\bar\eta_{\bar{\mathbf n}}^{\dn\up}\end{pmatrix},
  \label{eq:G}
\end{equation}
for $i=\up,\dn$, with $\bar V$ the \emph{coherence matrix} of the positron: one row for each non-longitudinal setting and one column for each
off-diagonal entry of its density matrix.

\subsubsection{Step 3c -- electron coherences}
With the roles of the beams exchanged, the longitudinal positron settings select the positron spin $j$ and the runs $(\mathbf m,\pm)$,
$(\mathbf n,\pm)$ give
\begin{equation}
  \begin{pmatrix}\Delta_x^{(\mathbf m,j)}\\[2pt] \Delta_x^{(\mathbf n,j)}\end{pmatrix}
  =V\begin{pmatrix}\Ix(\ketbra{\up j}{\dn j})\\[2pt]\Ix(\ketbra{\dn j}{\up j})\end{pmatrix},
  \qquad
  V=\begin{pmatrix}\eta_{\mathbf m}^{\up\dn}&\eta_{\mathbf m}^{\dn\up}\\[2pt] \eta_{\mathbf n}^{\up\dn}&\eta_{\mathbf n}^{\dn\up}\end{pmatrix}.
  \label{eq:Vmain}
\end{equation}

\subsubsection{Step 3d -- two-beam coherences}
In the four runs with both beams non-longitudinal, after subtracting the twelve known blocks with their weights, the weight of a two-beam block is
$\eta_a^{ik}\bar\eta_b^{jl}$, so
\begin{equation}
  \begin{pmatrix}\Delta_x^{(\mathbf m,\bar{\mathbf m})}\\ \Delta_x^{(\mathbf m,\bar{\mathbf n})}\\ \Delta_x^{(\mathbf n,\bar{\mathbf m})}\\ \Delta_x^{(\mathbf n,\bar{\mathbf n})}\end{pmatrix}
  =\big(V\otimes\bar V\big)
  \begin{pmatrix}\Ix(\ketbra{\up\up}{\dn\dn})\\ \Ix(\ketbra{\up\dn}{\dn\up})\\ \Ix(\ketbra{\dn\up}{\up\dn})\\ \Ix(\ketbra{\dn\dn}{\up\up})\end{pmatrix},
  \label{eq:twobeammain}
\end{equation}
solved with $(V\otimes\bar V)^{-1}=V^{-1}\otimes\bar V^{-1}$. This step gives the SM block $\Ix(\ketbra{\up\up}{\dn\dn})$.

All three systems are invertible exactly when the transverse projections of the two directions of each beam are nonzero and not parallel. For
transverse directions $\det V=\frac i2q_{\mathbf m}q_{\mathbf n}\sin(\psi_{\mathbf n}-\psi_{\mathbf m})$, largest for perpendicular directions.
The blocks are then assembled with Eq.~\eqref{eq:choidef}. As checks, $\Tr\Choi=\sigma_x(\rmix)/\mathcal N$, and in the SM the twelve
blocks outside the frames of Figure~\ref{fig:choiblocks} must be compatible with zero.

\subsubsection{Azimuthal dependence}
The beam spins are quantized along the beam axis, whereas the output triad follows the production plane. For collinear beams,
rotational invariance about the beam axis then fixes how every block depends on the azimuth $\phi$ of the production plane,
whatever the dynamics:
\begin{equation}
  \Ix\big(\ketbra{I}{J}\big)(\Theta,\phi)=e^{-i(m_{I}-m_{J})\phi}\;\Ix\big(\ketbra{I}{J}\big)(\Theta,0),
  \label{eq:azimuth}
\end{equation}
where $m_{I}$ is the projection of the total spin of the two-beam state $\ket I$ on the beam-spin axis, the $e^-$ direction $-\hat z$ ($m=+1$ for $\up\up$, $-1$ for $\dn\dn$,
$0$ for $\up\dn$ and $\dn\up$). The minus sign in the exponent appears because $\phi$ is measured about $+\hat z$, opposite to the beam-spin axis. The diagonal blocks and the pair $(\up\dn,\dn\up)$ do not depend on $\phi$.
The one-beam coherences carry $e^{\pm i\phi}$, and the two-beam coherence pair $(\up\up,\dn\dn)$ carries $e^{\pm2i\phi}$. With transverse beam axes fixed in the
laboratory, integrating over the full azimuth therefore removes every block with $m_{I}\ne m_{J}$. They are kept by defining the transverse
beam axes relative to the production plane, i.e.\ by weighting each event entering the block $(I,J)$ with $e^{\,i(m_{I}-m_{J})\phi}$. The
reconstruction then gives the blocks at $\phi=0$, and the dependence for laboratory-fixed axes follows from Eq.~\eqref{eq:azimuth}.
As a caveat, initial-state radiation and a beam crossing angle slightly break this symmetry.

The reconstruction is linear in the data, so statistical uncertainties propagate exactly (Appendix~\ref{sec:estimation}).

\section{Tau-pair production}
\label{sec:taus}

In this section we give the Choi matrix of $e^+e^-\to\tau^+\tau^-$ within QED (Section~\ref{sec:qed}), for the full electroweak process
(Section~\ref{sec:interference}) and with SMEFT operators (Section~\ref{sec:smeft}). All the quantities considered here are true (theoretical) ones and carry no hats.

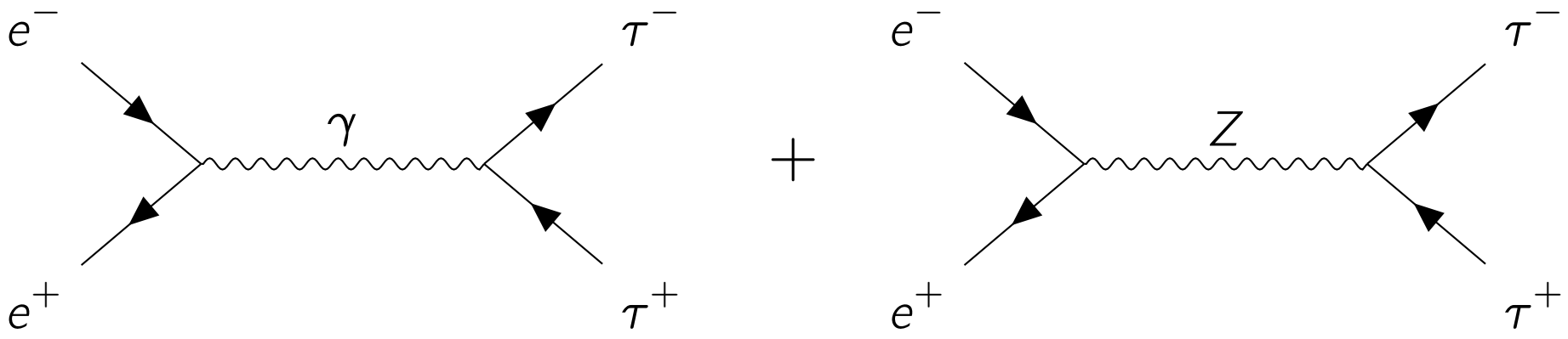
\begin{figure}[ht]
\centering
\begin{tikzpicture}[baseline=(a.base)]
\begin{feynman}
  \vertex (a) at (0,0);
  \vertex (b) at (2.2,0);
  \vertex (i1) at (-1.3,1.1) {$e^-$};
  \vertex (i2) at (-1.3,-1.1) {$e^+$};
  \vertex (f1) at (3.5,1.1) {$\tau^-$};
  \vertex (f2) at (3.5,-1.1) {$\tau^+$};
  \diagram*{
    (i1) -- [fermion] (a) -- [fermion] (i2),
    (a) -- [photon, edge label=$\gamma$] (b),
    (f2) -- [fermion] (b) -- [fermion] (f1),
  };
\end{feynman}
\end{tikzpicture}
\quad\raisebox{-0.1cm}{\Large$+$}\quad
\begin{tikzpicture}[baseline=(a.base)]
\begin{feynman}
  \vertex (a) at (0,0);
  \vertex (b) at (2.2,0);
  \vertex (i1) at (-1.3,1.1) {$e^-$};
  \vertex (i2) at (-1.3,-1.1) {$e^+$};
  \vertex (f1) at (3.5,1.1) {$\tau^-$};
  \vertex (f2) at (3.5,-1.1) {$\tau^+$};
  \diagram*{
    (i1) -- [fermion] (a) -- [fermion] (i2),
    (a) -- [boson, edge label=$Z$ ] (b),
    (f2) -- [fermion] (b) -- [fermion] (f1),
  };
\end{feynman}
\end{tikzpicture}
\caption{The two tree-level diagrams for $e^+e^-\to\tau^+\tau^-$ in the SM. The Choi matrix contains the square of each and their
interference.}
\label{fig:gammaZ}
\end{figure}

\subsection{QED}
\label{sec:qed}\label{sec:qed-setup}\label{sec:qed-results}

As a first step we consider the setup of the Belle II experiment and compute the Choi matrix by retaining only the first diagram in Figure~\ref{fig:gammaZ}, neglecting as well the electron mass as justified for $\sqrt s \simeq 10$ GeV. For beam spins $ij$ and $\tau$ spins $mn$, the amplitude of the process is
\begin{equation}
  \mathcal M^{ij}_{mn}=\frac{e^2Q_eQ_\tau}{s}\,\big[\bar v_j(p_+)\gamma^\mu u_i(p_-)\big]\big[\bar u_{m}(k_-)\gamma_\mu v_{n}(k_+)\big],
  \label{eq:MQED}
\end{equation}
and the blocks of the Choi matrix follow as in Ref.~\cite{ABEHS},
\begin{equation}
  \frac{d\,\Ix\big(\ketbra{ij}{kl}\big)_{mn,pq}}{d\Omega}=\frac{1}{\mathcal N}\,\frac{1}{2s}\,\frac{\beta}{32\pi^2}\;
  \mathcal M^{ij}_{mn}\big(\mathcal M^{kl}_{pq}\big)^* ,
  \label{eq:QEDblocks}
\end{equation}
where $p_\mp$ and $k_\mp$ are the momenta of $e^\mp$ and $\tau^\mp$, respectively, $\beta=\sqrt{1-4m_\tau^2/s}$ is the $\tau$
velocity in the center-of-mass frame, $1/(2s)$ the flux factor and $\beta\,d\Omega/(32\pi^2)$ the phase space. 

The bases used for the tomographic reconstruction are those of Appendix~\ref{sec:conventions}: the quantization direction for the beams is along the $e^-$ direction, and the description of the $\tau$ spins uses the triad $\{\hat r,\hat n,\hat k\}$. Helicity conservation gives
$\mathcal M^{\up\dn}_{mn}=\mathcal M^{\dn\up}_{mn}=0$, so only $\ket{\up\up}=e^-_Re^+_L$ and $\ket{\dn\dn}=e^-_Le^+_R$ contribute to the process, and the only nonzero blocks in the Choi matrix are the two diagonal ones and the coherence pair $(\up\up,\dn\dn)$. With this structure, only four settings suffice to perform the full tomographic reconstruction of the process, for instance the $(+,+)$, $(-,-)$, $(x,x)$ and $(x,y)$ beam settings with the transverse beam axes tied to the production plane.

The closed forms of the blocks, at fixed angle and averaged over the distribution of events, are given in Appendix~\ref{app:qedcalc} together with the full computation. The unpolarized total cross section
is $\sigma_N=\frac12\sigma_{\rm pt}\,\beta(3-\beta^2)$, with $\sigma_{\rm pt}=4\pi\alpha^2/3s$ and $\alpha=e^2/4\pi$, the standard QED result. The
output marginal at fixed $\Theta$, i.e.\ the $\tau$-pair state for unpolarized beams, reproduces the known QED spin correlations,
\begin{equation}
\begin{gathered}
  C_{rr}=\frac{(2-\beta^2)s_\Theta^2}{D},\qquad
  C_{nn}=-\frac{\beta^2s_\Theta^2}{D},\qquad
  C_{kk}=\frac{2-(2-\beta^2)s_\Theta^2}{D},\\
  C_{rk}=C_{kr}=-\frac{2\tilde m\,s_\Theta c_\Theta}{D},\qquad
  B^\pm=0,\qquad D=2-\beta^2s_\Theta^2 ,
\end{gathered}
\label{eq:qedcorr}
\end{equation}
with $c_\Theta=\cos\Theta$, $s_\Theta=\sin\Theta$ and $\tilde m=2m_\tau/\sqrt s$, the inverse Lorentz factor of the $\tau$ lepton, which controls
the helicity-flip amplitudes.

\begin{figure}[ht]
\centering
\includegraphics[width=0.78\textwidth]{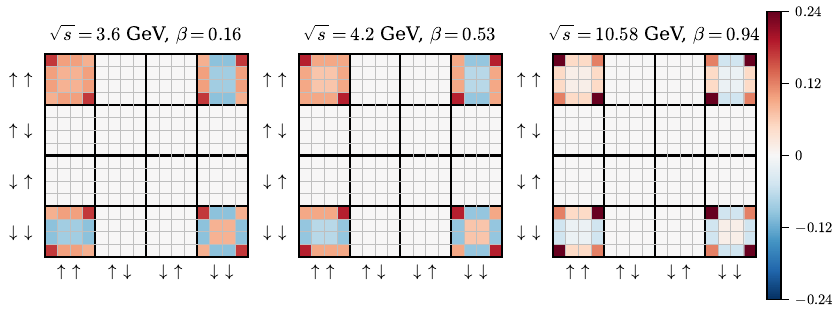}
\caption{Choi matrix of $e^+e^-\to\gamma^*\to\tau^+\tau^-$ over the full phase space, with transverse beam axes tied to the production plane. The matrices use the process normalization: each matrix is divided by its own $\sigma_N$ and has unit trace. Rows and columns are ordered as input $\otimes$ output: the thick lines separate the input blocks, labeled by the
beam spins, and inside each block the output index runs over $\up\up,\up\dn,\dn\up,\dn\dn$.}
\label{fig:qedchoi}
\end{figure}

Figure~\ref{fig:qedchoi} shows the full-phase-space Choi matrix, with the process normalization, at three energies, from near threshold to the Belle II energy $\sqrt s=10.58$~GeV. Inside each block, the corner entries (outputs $\up\up$ and $\dn\dn$, opposite $\tau$ helicities) depend on energy only through the overall factor $1/(3-\beta^2)$ of Eq.~\eqref{eq:QEDfull}, which raises them from $\frac16$ and $\frac1{12}$ at threshold to $\frac14$ and $\frac18$ at high energy. The
entries involving the outputs $\up\dn$ and $\dn\up$, instead, require a helicity flip and are thus proportional to $\tilde m=2m_\tau/\sqrt s$ and vanish as the energy grows.  The Choi matrix has  at most rank 3 as the amplitudes contain only three independent angular functions: $1$, $\cos\Theta$ and
$\sin\Theta$. The rank drops to 2 for massless $\tau$ leptons. Entanglement and other nonlinear properties are discussed in Section~\ref{sec:fixed}.

\subsection{Full electroweak contribution and $\gamma$--$Z$ interference}
\label{sec:interference}

The Choi matrix is bilinear in the amplitude and therefore contains every interference term exactly, resolving contributions that
conventional observables add together. With unpolarized beams we measure only the sum of the diagonal blocks, $\Tr_{\rm in}\Choi$, which in
the SM reduces to the sum of the $\up\up$ and $\dn\dn$ blocks. If two diagrams couple differently to the two beam helicities, as the photon
and the $Z$ boson do, their interference enters these two blocks with different weights, and the sum retains only one combination of them,
whereas the other gives the left--right asymmetries. Longitudinally polarized beams separate the two blocks, and transverse polarization
gives access to the coherence blocks. In terms of parameters, unpolarized beams fix 16 of the 256 real parameters of the Choi matrix,
longitudinal polarization fixes 64, and only the 16 settings fix all of them. As a caveat, the size of an interference term, which we measure
below with $\|\widetilde{\mathcal I}_{\gamma Z}\|/\|\Choi\|$, does not quantify its significance: whether a larger term yields a better
measurement must be decided with a statistic that accounts for the covariance of the reconstruction and for the detector and beam effects.
We leave such a realistic study for future work.

When the weak contribution is included (second diagram in Figure~\ref{fig:gammaZ}), the $Z$ boson couples to a fermion $f$ through
\begin{equation}
  \mathcal L_{Zff}=-\frac{e}{s_Wc_W}\,Z_\mu\,\bar\psi_f\gamma^\mu\big(g^f_LP_L+g^f_RP_R\big)\psi_f,
  \qquad g^f_L=T^f_3-Q_fs_W^2,\quad g^f_R=-Q_fs_W^2,
\end{equation}
with $P_{L,R}=\frac12(1\mp\gamma_5)$, $s_W=\sin\theta_W$, $c_W=\cos\theta_W$ and, for the charged leptons, $T^f_3=-\frac12$ and $Q_f=-1$. The
$Z$ boson propagator contributes $\chi(s)=s/(s-m_Z^2+im_Z\Gamma_Z)$, with $m_Z$ and $\Gamma_Z$ the mass and width of the $Z$ boson, respectively. The amplitude is then the sum $\mathcal M=\mathcal M_\gamma+\mathcal M_Z$, and every entry of
the Choi matrix, bilinear in the amplitudes, contains the two squares and the interference term: $\mathcal M\mathcal M^*=\mathcal M_\gamma\mathcal M_\gamma^*+\mathcal M_Z\mathcal M_Z^*+\big(\mathcal M_\gamma\mathcal M_Z^*+\mathcal M_Z\mathcal M_\gamma^*\big)$.

The current of the massless electron still conserves helicity, so only $\ket{\up\up}=e^-_Re^+_L$ and $\ket{\dn\dn}=e^-_Le^+_R$ contribute and
the block structure is that of QED. We label these two beam states with the electron helicity, $X=R$ for $\ket{\up\up}$ and $X=L$ for
$\ket{\dn\dn}$. The two diagrams couple differently to them and to the vector and axial currents of the $\tau$ lepton.  With $g^\tau_{V,A}=\frac12(g^\tau_L\pm g^\tau_R)$ we define
\begin{equation}
  V_X(s)=Q_eQ_\tau+\frac{g^e_X\,g^\tau_V}{s_W^2c_W^2}\,\chi(s),\qquad
  A_X(s)=\frac{g^e_X\,g^\tau_A}{s_W^2c_W^2}\,\chi(s),\qquad a_X^\pm=V_X\pm\beta A_X ,
\end{equation}
so that $V_X$ contains the photon and the vector part of the $Z$ boson, and $A_X$ the axial part. In the notation of Eq.~\eqref{eq:QEDamp}, up to the overall
factor $-e^2$, which cancels with the process normalization, the amplitude matrix has the two nonzero columns
\begin{equation}
\begin{aligned}
  k_R&=\big((1-c_\Theta)\,a_R^+,\ \tilde m s_\Theta V_R,\ \tilde m s_\Theta V_R,\ (1+c_\Theta)\,a_R^-\big)^T,\\
  k_L&=\big((1+c_\Theta)\,a_L^+,\ -\tilde m s_\Theta V_L,\ -\tilde m s_\Theta V_L,\ (1-c_\Theta)\,a_L^-\big)^T,
\end{aligned}
\label{eq:EWamp}
\end{equation}
which reduce to $k_\pm$ of Eq.~\eqref{eq:QEDamp} for $V_X=1$, $A_X=0$. The entries with opposite $\tau$ helicities carry $V_X\pm\beta A_X$, i.e.\ the chiral
couplings of the $\tau$ lepton for $\beta\to1$, while the helicity flips carry only $V_X$: the current of the massless electron is conserved, so
the axial current of the $\tau$ pair does not couple to equal helicities. The blocks are $\Ix(\ketbra{X}{X'})\propto k_Xk_{X'}^\dagger$, and the
integral over the solid angle gives, in the same notation as Eq.~\eqref{eq:QEDfull},
\begin{equation}
\begin{aligned}
  \Ix(\ketbra{\up\up}{\up\up})&=\frac{3}{2D}\begin{pmatrix}
    \frac83|a_R^+|^2&h\,a_R^+V_R^*&h\,a_R^+V_R^*&\frac43a_R^+a_R^{-*}\\
    h\,V_Ra_R^{+*}&g|V_R|^2&g|V_R|^2&h\,V_Ra_R^{-*}\\
    h\,V_Ra_R^{+*}&g|V_R|^2&g|V_R|^2&h\,V_Ra_R^{-*}\\
    \frac43a_R^-a_R^{+*}&h\,a_R^-V_R^*&h\,a_R^-V_R^*&\frac83|a_R^-|^2\end{pmatrix},\\[4pt]
  \Ix(\ketbra{\up\up}{\dn\dn})&=\frac{3}{2D}\begin{pmatrix}
    \frac43a_R^+a_L^{+*}&-h\,a_R^+V_L^*&-h\,a_R^+V_L^*&\frac83a_R^+a_L^{-*}\\
    h\,V_Ra_L^{+*}&-g\,V_RV_L^*&-g\,V_RV_L^*&h\,V_Ra_L^{-*}\\
    h\,V_Ra_L^{+*}&-g\,V_RV_L^*&-g\,V_RV_L^*&h\,V_Ra_L^{-*}\\
    \frac83a_R^-a_L^{+*}&-h\,a_R^-V_L^*&-h\,a_R^-V_L^*&\frac43a_R^-a_L^{-*}\end{pmatrix},
\end{aligned}
\label{eq:EWfull}
\end{equation}
with $h=\pi\tilde m/2$, $g=4\tilde m^2/3$ and $D=\sum_{X}\big[(3-\beta^2)|V_X|^2+2\beta^2|A_X|^2\big]$. The block $\Ix(\ketbra{\dn\dn}{\dn\dn})$ follows from the
first by $R\to L$ and $h\to-h$, and $\Ix(\ketbra{\dn\dn}{\up\up})$ is the adjoint of the second. These blocks use the process normalization, and $D$ is the
unpolarized cross section, $\sigma_N=\pi\alpha^2\beta D/3s$, which for $V_X=1$, $A_X=0$ is the QED result of Section~\ref{sec:qed}.

The traces of the two diagonal blocks give the weights of the two beam helicities in the unpolarized rate,
$w_X=[(3-\beta^2)|V_X|^2+2\beta^2|A_X|^2]/D$, with $w_R+w_L=1$. In QED the two weights are equal, $w_R=w_L=\frac12$, whereas at the pole
$w_L>w_R$ because the $Z$ boson couples more strongly to the left-handed electron. The coherence block is built from the products
$a_R^\pm a_L^{\pm*}$ and $V_RV_L^*$, and is therefore sensitive to the relative phase of the amplitudes of the two beam helicities. Its
imaginary part is controlled by $\mathrm{Im}\,(V_RV_L^*)=(g^e_R-g^e_L)\,g^\tau_V\,\mathrm{Im}\,\chi/(s_W^2c_W^2)$, which is nonzero because
$g^e_R\neq g^e_L$ and originates only from the $Z$ boson width. More generally, the photon part of $V_X$ is real, so that the real and
imaginary parts of the interference are controlled by $\mathrm{Re}\,\chi$ and $\mathrm{Im}\,\chi$, respectively. In the diagonal blocks,
the imaginary part of the entry between the outputs $\up\up$ and $\dn\dn$ gives the T-odd correlation $C_{rn}$ and is proportional to
$\mathrm{Im}\,(a_X^+a_X^{-*})=-2\beta\,\mathrm{Im}\,(V_XA_X^*)$, which vanishes in QED and in the limit of vanishing $Z$ boson width.

\begin{figure}[tbph!]
\centering
\includegraphics[width=0.92\textwidth]{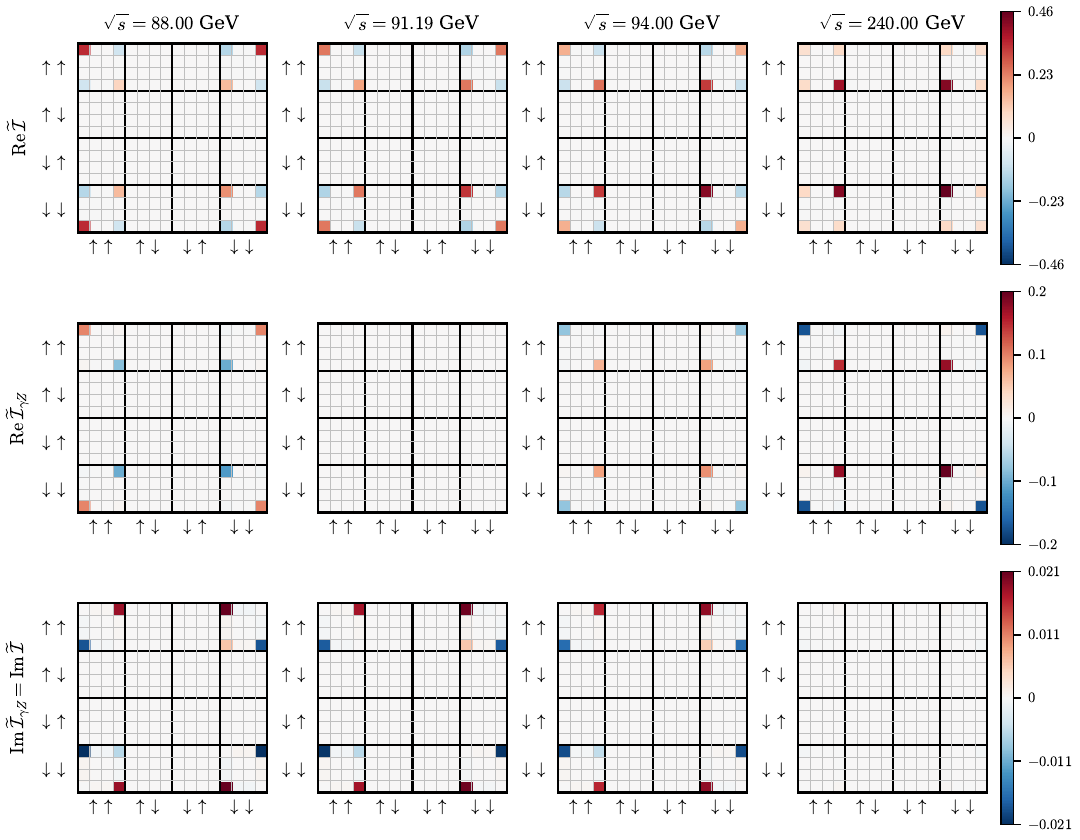}
\caption{Choi matrix of $e^+e^-\to\gamma^*/Z\to\tau^+\tau^-$ (top), and the real (middle) and imaginary (bottom) parts of its $\gamma$--$Z$
interference term, at four energies over the full phase space. The real part follows $\mathrm{Re}\,\chi(s)$ and changes sign across the pole
($\|\widetilde{\mathcal I}_{\gamma Z}\|/\|\widetilde{\mathcal I}\|=0.55$ at 240~GeV). The imaginary part follows $\mathrm{Im}\,\chi(s)$, i.e.\ the
$Z$ boson width. We use the process normalization, with all panels divided by the trace of the full SM matrix. The conventions are those of Figure~\ref{fig:qedchoi}, and each row
has its own color scale.}
\label{fig:ewchoi}
\end{figure}

At each phase-space point $p$ the process is described by a single Kraus operator, the amplitude matrix $K(p)=\sum_dK_d(p)$, where
$d\in\{\gamma,Z,\dots\}$ labels the diagrams. Writing $\ket{K}\!\rangle$ for its vectorized form on the input $\otimes$ output basis, the
Choi matrix of the bin is
\begin{equation}
  \widetilde{\mathcal I}_x\propto\frac{1}{\mathcal N}\int_x d\Pi\,\ket{K}\!\rangle\langle\!\bra{K}
  =\frac{1}{\mathcal N}\sum_{d,d'}\int_x d\Pi\,\ket{K_d}\!\rangle\langle\!\bra{K_{d'}} ,
  \label{eq:split}
\end{equation}
where $d\Pi$ is the phase-space element. For a given process the sum contains the two squares and the interference,
$\widetilde{\mathcal I}=\widetilde{\mathcal I}_{\gamma\gamma}+\widetilde{\mathcal I}_{ZZ}+\widetilde{\mathcal I}_{\gamma Z}$, where the last
term collects the two cross terms with $d\neq d'$. This decomposition is exact for every normalization, whereas under a variation of the
couplings it is an exact split only for a fixed normalization (Section~\ref{sec:step2}).

Figure~\ref{fig:ewchoi} shows the electroweak Choi matrix and its $\gamma$--$Z$ interference at $\sqrt s=88$, 91.19, 94 and 240~GeV over the
full phase space, with the process normalization. The figure is a decomposition of one matrix, not an exact split in the sense of
Section~\ref{sec:step2}: since only the full SM matrix is normalized, its photon, $Z$ boson and interference terms share one denominator
and add up exactly to the Choi matrix in the process normalization. If we treat the $Z$ boson coupling as a parameter,
$\mathcal M=\mathcal M_\gamma+\epsilon\,\mathcal M_Z$, the Choi matrix takes the form $J_0+\epsilon J_1+\epsilon^2J_2$, where at $\epsilon=1$
and up to the common normalization $J_0=\widetilde{\mathcal I}_{\gamma\gamma}$, $J_1=\widetilde{\mathcal I}_{\gamma Z}$ and
$J_2=\widetilde{\mathcal I}_{ZZ}$, which is the structure of Eq.~\eqref{eq:smeftsplit} for new physics. The interference populates three
parts of the Choi matrix:

\begin{itemize}[nosep]
  \item \emph{Diagonal blocks and trace.} These contain $\mathrm{Re}(\mathcal M_\gamma\mathcal M_Z^*)$, the interference seen in the rate,
        where a shift of the $Z$ boson couplings would also appear.
  \item \emph{T-odd output entries.} These are the entries with one index along $\hat n$ ($B_n$, $C_{rn}$, $C_{nr}$, $C_{nk}$, $C_{kn}$).
        They contain the absorptive part $\mathrm{Im}(\mathcal M_\gamma\mathcal M_Z^*)$, which is proportional to the $Z$ boson width and
        invisible in the rate, as is the contribution of a CP-odd electric dipole. The correlation $C_{rn}=C_{nr}$ has opposite signs for
        the two beam helicities and largely cancels for unpolarized beams.
  \item \emph{Coherence blocks.} The block $\Ix(\ketbra{\up\up}{\dn\dn})\propto\mathcal M^{\up\up}(\mathcal M^{\dn\dn})^*$ gives the
        relative phase of the $e_R$ and $e_L$ couplings, including cross terms between diagrams. It is reached only with transverse
        polarization, and it carries about half of the $\gamma$--$Z$ interference at all four energies. The interference of scalar terms,
        instead, lies entirely in the mixed blocks defined in Section~\ref{sec:smeft}.
\end{itemize}

The interference is much more visible in the Choi matrix than in the rate: near the pole its share of the Choi matrix,
$\|\widetilde{\mathcal I}_{\gamma Z}\|/\|\Choi\|$, is two orders of magnitude larger than the relative change that it induces in the
unpolarized rate, which vanishes at the pole itself. The relative phase of the two amplitudes determines where the interference appears:
in the real part of the Choi matrix far from the pole, where $\chi$ is nearly real, and in the imaginary part at the pole, where $\chi$ is
imaginary. New physics follows the same pattern (Section~\ref{sec:smeft}): its effect is larger on the Choi matrix than on the rate, and
the real and imaginary parts exchange their roles in the same way. Notice that the interference terms are Hermitian operators with
eigenvalues of both signs, and only the complete sum is positive.

\subsection{SMEFT}
\label{sec:smeft}

New physics modifies the amplitude, and hence the Choi matrix. In the
SMEFT~\cite{Buchmuller:1986,Grzadkowski:2010,Brivio:2017} its tree-level effects on $e^+e^-\to\tau^+\tau^-$ come from dimension-six
operators, $\sum_kC_k\mathcal O_k/\Lambda^2$, which also set the energy dependence of each contribution.

The classes relevant to the process at hand are:
\begin{itemize}[nosep]
  \item \emph{Higgs-current operators} ($\mathcal O_{Hl}^{(1)}$, $\mathcal O_{Hl}^{(3)}$, $\mathcal O_{He}$), which shift the $Z$ boson couplings of the
        electron and the $\tau$ lepton, $\delta g_{L,R}\propto v^2/\Lambda^2$, with $v$ the Higgs boson vacuum expectation value, and have their largest effect near the
        $Z$ pole.
  \item \emph{four-lepton operators} ($\mathcal O_{ll}$, $\mathcal O_{ee}$, $\mathcal O_{le}$ with electron and $\tau$ flavor indices), which
        give vector contact terms for each chirality combination, with amplitudes growing as $s/\Lambda^2$. For flavor indices arranged so that
        a Fierz rearrangement applies, $\mathcal O_{le}$ also produces a scalar structure, via
        $(\bar\psi_1\gamma^\mu P_L\psi_2)(\bar\psi_3\gamma_\mu P_R\psi_4)=-2(\bar\psi_1P_R\psi_4)(\bar\psi_3P_L\psi_2)$.
  \item \emph{dipole operators} ($\mathcal O_{eB}$, $\mathcal O_{eW}$ with $\tau$ flavor), which give the photon and $Z$ boson dipole couplings of the
        $\tau$ lepton, of size $\propto m_\tau v/\Lambda^2$, through the rotation of the $B$ and $W^3$ fields to the photon and the $Z$ boson.
\end{itemize}
There is no purely leptonic dimension-six tensor operator.

At tree level every interaction relevant to $e^+e^-\to\tau^+\tau^-$ is the product of an electron bilinear and a $\tau$-lepton bilinear.
Up to conventions for the overall phases, the amplitude containing the Dirac structures generated by these operators is
\begin{equation}
\begin{aligned}
 \mathcal M&=\sum_{V=\gamma,Z}g_V^2\,P_V(s)\,\big[\bar v_{e^+}\gamma_\mu\big(v^V_e-a^V_e\gamma_5\big)u_{e^-}\big]\big[\bar u_{\tau^-}\Gamma^\mu_V\,v_{\tau^+}\big]
 +\sum_{\Gamma}\kappa_\Gamma\,\big[\bar v_{e^+}\Gamma_e\,u_{e^-}\big]\big[\bar u_{\tau^-}\Gamma_\tau\,v_{\tau^+}\big],\\
 \Gamma^\mu_V&=\gamma^\mu\big(v^V_\tau-a^V_\tau\gamma_5\big)+\frac{i\sigma^{\mu\nu}q_\nu}{2m_\tau}\,F^V_2+\frac{\sigma^{\mu\nu}\gamma_5q_\nu}{2m_\tau}\,F^V_3 ,
\end{aligned}
\label{eq:genamp}
\end{equation}
where $q=p_{\tau^-}+p_{\tau^+}$ is the total momentum of the pair, $P_\gamma=1/s$ and $P_Z=1/(s-m_Z^2+im_Z\Gamma_Z)$ are the propagators,
$g_\gamma=e$ and $g_Z=e/(2s_Wc_W)$ the couplings, and the vector and axial charges are $v^\gamma_f=Q_f$, $a^\gamma_f=0$,
$v^Z_f=g^f_L+g^f_R$ and $a^Z_f=g^f_L-g^f_R$. The first term describes the $s$-channel exchange of a photon or a $Z$ boson, whereas the
second collects the contact interactions, for which $\Gamma_e\otimes\Gamma_\tau$ is either $\gamma_\mu P_X\otimes\gamma^\mu P_Y$ (vector)
or $P_X\otimes P_Y$ (scalar and pseudoscalar), with $X,Y=L,R$ the chiralities of the electron and of the $\tau$ lepton, respectively. This
is the usual parametrization of $\tau$-pair production~\cite{Bernreuther:1996,Bernabeu:2004}, extended by the contact terms. In the SM at
tree level $F^V_2=F^V_3=0$ and $\kappa_\Gamma=0$, and the operators modify the amplitude in three ways:
\begin{itemize}[nosep]
  \item \emph{Coupling shifts.} The couplings of the $Z$ boson change as $v^Z_\tau\to v^Z_\tau+\delta g_V^\tau$ and
        $a^Z_\tau\to a^Z_\tau+\delta g_A^\tau$, and likewise for the electron.
  \item \emph{Dipole couplings.} The form factors $F^V_2$ and $F^V_3$ are the magnetic and the electric (CP-odd) dipoles. For the photon
        $F^\gamma_2=Q_\tau\Delta a_\tau$ and $F^\gamma_3=-2m_\tau d_\tau/e$, with $\Delta a_\tau$ the shift of the anomalous magnetic moment
        and $d_\tau$ the electric dipole moment. Here $Q_\tau=-1$ is the factor in $v^\gamma_\tau$, so that $\Delta a_\tau$ and $d_\tau$ are
        defined relative to the charge, as in Ref.~\cite{Aebischer:2021}. For the $Z$ boson $F^Z_{2,3}$ are the weak
        dipoles~\cite{Bernabeu:2004,LoChiatto:2024,Buttazzo:2026,Kosnik:2026}, and we treat all the dipoles as constants at a given $\sqrt s$.
  \item \emph{Contact terms.} The coefficients $\kappa_\Gamma$ multiply the vector ($\kappa_{XY}$) and the scalar structures.
\end{itemize}
Each operator multiplies a fixed structure, hence the amplitude takes the form
$\mathcal M=\mathcal M_{\rm SM}+\sum_k(C_k/\Lambda^2)\,\mathcal M_k$.

The tree-level amplitude is linear in the coefficients $C_k$, whose relation to the parameters of Eq.~\eqref{eq:genamp} is given in
Eq.~\eqref{eq:smeftmap} below, and the Choi matrix is bilinear in the vectorized amplitudes of Eq.~\eqref{eq:split}. For a fixed
normalization (Section~\ref{sec:step2}) its dependence on the coefficients is therefore exactly quadratic,
\begin{equation}
  \widetilde{\mathcal I}_x=J_0+\sum_k\frac{C_k}{\Lambda^2}\,J_1^{(k)}+\sum_{k,l}\frac{C_kC_l}{\Lambda^4}\,J_2^{(kl)},
  \label{eq:smeftsplit}
\end{equation}
where $J_0$ is the SM Choi matrix, $J_1^{(k)}\propto\int_xd\Pi\,\big(\ket{K_{\rm SM}}\!\rangle\langle\!\bra{K_k}+\ket{K_k}\!\rangle\langle\!\bra{K_{\rm SM}}\big)$
is the interference of the operator $k$ with the SM, and $J_2^{(kl)}\propto\int_xd\Pi\,\ket{K_k}\!\rangle\langle\!\bra{K_l}$, symmetrized in
$k$ and $l$, is the product of the new amplitudes. The interference terms are Hermitian with eigenvalues of both signs, whereas
$J_2^{(kk)}$ is positive semidefinite. The coefficients are real, a complex coefficient being treated as two real parameters, and
$\Gamma_Z$ and the electroweak inputs are held fixed. We use the fixed SM normalization for all three terms, and the patterns of $J_1$ and
the ratios $\|\Delta J\|/\|J_0\|$ and $\Delta\sigma/\sigma$ shown below do not depend on the value of $\sigma_N^{\rm SM}$. The
$\tau$-flavored coefficients used below leave the inputs unchanged. The coefficients that enter the determination of $G_F$, namely
$C_{Hl}^{(3)}$ of the muon and of the electron and $C_{ll}^{e\mu\mu e}$, instead shift $s_W^2$ as well, and for them the shift of the inputs
must be included. As an expansion in the SMEFT, Eq.~\eqref{eq:smeftsplit} is complete only at order $1/\Lambda^2$, since at order
$1/\Lambda^4$ there are also dimension-eight operators, double insertions of dimension-six operators, and the dependence of $\Gamma_Z$ and
of the input parameters on the $C_k$. We include none of these, hence the consistent truncation keeps only the linear term. The quadratic
term then serves as an indicator of the validity of the expansion: for $C=0.1$~TeV$^{-2}$ it is below 3\% of the linear term for all the
coefficients defined below. Interference terms $J_1^{(k)}$ that are nearly parallel would give flat directions in a global fit, which can
be lifted by the different block patterns and energy dependences of the operators and by combining several center-of-mass energies. Among
the coefficients defined below, the linear terms are closest to parallel for $C_{HL}$ and $C_{LL}$ at 240~GeV.

The operators populate definite blocks of the Choi matrix, depending on the beam helicities to which they couple. We call
$\mathcal A=\{\up\up,\dn\dn\}$ the set of inputs allowed in the SM and $\mathcal F=\{\up\dn,\dn\up\}$ that of the forbidden ones. The mixed
blocks, with one index in $\mathcal A$ and one in $\mathcal F$, are exactly the one-beam coherences of Figure~\ref{fig:choiblocks}.
\begin{itemize}[nosep]
  \item \emph{Vector and axial-vector electron currents.} The coupling shifts, the vector contact terms and the dipoles, whose electron
        side is the photon or $Z$ boson current, couple only to $\mathcal A$, hence their $J_1$ and $J_2$ lie in the blocks that the SM
        populates.
  \item \emph{Scalar electron bilinears.} These couple only to $\mathcal F$, so that their $J_1$ lies entirely in the mixed blocks, which
        are reached only with transverse polarization and carry the azimuthal phase $e^{\pm i\phi}$, and their $J_2$ in the $\mathcal F$
        blocks. As a consequence, they are invisible at linear order with unpolarized or longitudinally polarized beams.
  \item \emph{Chirality flips at the $\tau$ vertex.} The dipoles interfere with the SM in the rate only with a suppression factor
        $m_\tau/\sqrt s$, whereas they enter the off-diagonal entries of the output linearly and without this suppression. The CP-odd
        structures, instead, leave the unpolarized rate unchanged at linear order.
\end{itemize}
Nonzero entries in the twelve blocks that vanish in the SM are a direct signature of new chiral structures, which is why all 16 settings
are needed for a reconstruction that does not assume the SM structure. The unpolarized rate measures a single direction of the
256-dimensional space, the trace, and most of $J_1$ is therefore invisible to it. As for the electroweak interference
(Section~\ref{sec:interference}), the size of $J_1$ alone does not quantify the significance, which requires the covariance of the
reconstruction (Appendix~\ref{sec:estimation}).

We define the coefficients directly in the broken phase and in units of TeV$^{-2}$, i.e.\ with $\Lambda=1$~TeV:
$C_{HL}=C_{Hl}^{(1)}+C_{Hl}^{(3)}$ and $C_{He}$ are the coefficients of the Higgs-current operators, $C_{XY}$ those of the vector contact
terms $(\bar e\gamma_\mu P_Xe)(\bar\tau\gamma^\mu P_Y\tau)/\Lambda^2$, $C_{\tau\gamma}$ and $C_{\tau Z}$ those of the dipole term
$v\,\bar\tau_R\sigma^{\mu\nu}\tau_L F_{\mu\nu}/\sqrt2\Lambda^2$ and of its analog with $Z_{\mu\nu}$, together with their Hermitian
conjugates, and $C_S$ that of the chiral scalar term $(\bar eP_Re)(\bar\tau P_L\tau)/\Lambda^2$, whose Hermitian conjugate
$(\bar eP_Le)(\bar\tau P_R\tau)/\Lambda^2$ carries $C_S^*$. These coefficients map onto the parameters of Eq.~\eqref{eq:genamp} as
\begin{equation}
\begin{gathered}
  \delta g^\tau_L=-\frac{v^2}{2\Lambda^2}C_{HL},\qquad \delta g^\tau_R=-\frac{v^2}{2\Lambda^2}C_{He},\qquad
  \kappa_{XY}=\frac{C_{XY}}{\Lambda^2},\qquad \kappa_S^{RL}=\frac{C_S}{\Lambda^2},\qquad \kappa_S^{LR}=\frac{C_S^*}{\Lambda^2},\\
  F^\gamma_2=-\frac{2\sqrt2\,m_\tau v}{e\Lambda^2}\,\mathrm{Re}\,C_{\tau\gamma},\qquad
  F^\gamma_3=-\frac{2\sqrt2\,m_\tau v}{e\Lambda^2}\,\mathrm{Im}\,C_{\tau\gamma},\\
  F^Z_2=-\frac{2\sqrt2\,m_\tau v}{g_Z\Lambda^2}\,\mathrm{Re}\,C_{\tau Z},\qquad
  F^Z_3=-\frac{2\sqrt2\,m_\tau v}{g_Z\Lambda^2}\,\mathrm{Im}\,C_{\tau Z},
\end{gathered}
\label{eq:smeftmap}
\end{equation}
where $\delta g_{V,A}^\tau=\delta g_L^\tau\pm\delta g_R^\tau$ and $\kappa_S^{RL}$ is the coefficient of $P_R\otimes P_L$. With $Q_\tau=-1$,
the photon dipoles correspond to
\begin{equation}
  \Delta a_\tau=\frac{2\sqrt2\,m_\tau v}{e\Lambda^2}\,\mathrm{Re}\,C_{\tau\gamma},\qquad
  |d_\tau|=\frac{\sqrt2\,v}{\Lambda^2}\,\big|\mathrm{Im}\,C_{\tau\gamma}\big| .
\end{equation}

In terms of the Warsaw dipole coefficients of SMEFTsim~\cite{Brivio:2017sim,Brivio:2020sim}, $C_{\tau\gamma}=(c_WC_{eB}-s_WC_{eW})^*$ and
$C_{\tau Z}=-(s_WC_{eB}+c_WC_{eW})^*$, where the complex conjugates appear because the Warsaw operators $\mathcal O_{eB}$ and
$\mathcal O_{eW}$ have the chirality $\bar\tau_L\sigma^{\mu\nu}\tau_R$, opposite to that of the terms defining $C_{\tau\gamma}$ and
$C_{\tau Z}$. The operators are those of Refs.~\cite{Grzadkowski:2010,Brivio:2017}, and the dipole relations follow
Ref.~\cite{Aebischer:2021}, whose form factors are defined relative to the charge. These relations agree with Ref.~\cite{LoChiatto:2024}
for $\Delta a_\tau$ and $d_\tau$ (for the coefficient of $\bar\tau_L\sigma^{\mu\nu}\tau_R$) and in magnitude with
Ref.~\cite{Buttazzo:2026}. The normalization of $C_{XY}$ and $C_S$ is our own, and in the Warsaw basis the $\tau$-flavored coefficients
read $C_{LL}=2\big(C_{ll}^{ee\tau\tau}+C_{ll}^{e\tau\tau e}\big)$, $C_{LR}=C_{le}^{ee\tau\tau}$, $C_{RL}=C_{le}^{\tau\tau ee}$,
$C_{RR}=2\big(C_{ee}^{ee\tau\tau}+C_{ee}^{e\tau\tau e}\big)$ and $C_S=-2C_{le}^{e\tau\tau e}$, where $C_{RR}=4C_{ee}^{ee\tau\tau}$ if its two
terms are equal. The second terms of $C_{LL}$ and $C_{RR}$ come from the Fierz identity
$(\bar\psi_1\gamma^\mu P_L\psi_2)(\bar\psi_3\gamma_\mu P_L\psi_4)=(\bar\psi_1\gamma^\mu P_L\psi_4)(\bar\psi_3\gamma_\mu P_L\psi_2)$, with $P_R$
in place of $P_L$ for $C_{RR}$, whereas $C_S$ follows from $\mathcal O_{le}$ through the Fierz identity given above.

\begin{figure}[ht]
\centering
\includegraphics[width=\textwidth]{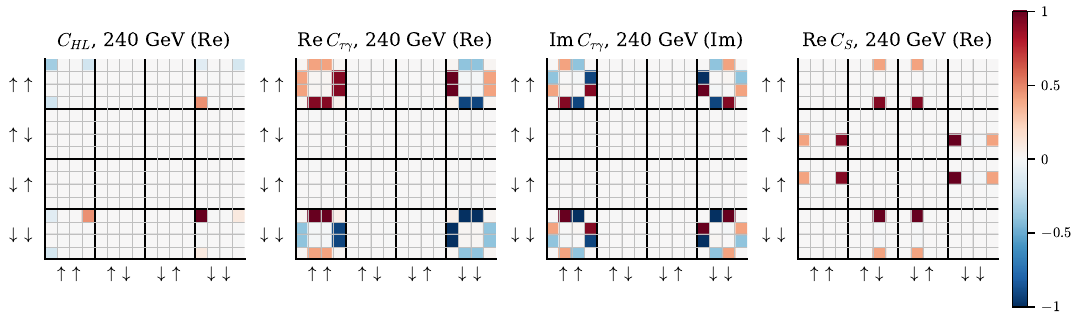}
\caption{Pattern of the interference term $J_1$ at $\sqrt s=240$~GeV for four SMEFT coefficients, scaled to a maximum entry of 1. For each
coefficient we show the dominant part, real or imaginary. We use the fixed SM normalization (SM $\sigma_N$ held fixed), and the pattern
does not depend on the value of the constant. The conventions are those of Figure~\ref{fig:qedchoi}.}
\label{fig:smeft240}
\end{figure}

At the $Z$ pole, $C_{HL}$ changes the Choi matrix and the rate by similar amounts, whereas the weak electric dipole
$\mathrm{Im}\,C_{\tau Z}$ changes the Choi matrix but has no linear effect on the rate. The coefficient $C_{LL}$ couples only to
left-handed electrons, hence its $J_1$ lies in the $\dn\dn$ block and in the coherence blocks. Figure~\ref{fig:smeft240} shows the
interference term $J_1$ at 240~GeV for four coefficients: $C_{HL}$, which shifts the left-handed $Z\tau\tau$ coupling,
$\mathrm{Re}\,C_{\tau\gamma}$ and $\mathrm{Im}\,C_{\tau\gamma}$, the magnetic and electric dipoles, and $\mathrm{Re}\,C_S$, the scalar
contact term. The coefficient $C_{HL}$ populates the same entries as the SM, the corners of the $\{\up\up,\dn\dn\}$ blocks, and changes
the rate. The dipoles, instead, populate the entries that connect a helicity-conserving output with a helicity-flip one, in the diagonal
and in the coherence blocks. For $\mathrm{Re}\,C_{\tau\gamma}$ almost none of $\|J_1\|^2$ is visible in the rate, whereas for
$\mathrm{Im}\,C_{\tau\gamma}$ the interference term is traceless, $\mathrm{Tr}\,J_1=0$, and populates the imaginary part of the Choi matrix,
i.e.\ the T-odd correlations. The scalar term $\mathrm{Re}\,C_S$ lies entirely in the mixed blocks, is traceless, and is reached only with
transverse polarization. At 240~GeV the SM amplitude is nearly real, so that a real coefficient interferes in the real part of $\Choi$ and
$\mathrm{Im}\,C_{\tau\gamma}$ in the imaginary part. At the pole the roles are exchanged for the dipoles and the scalar coefficient,
whereas $C_{HL}$ keeps interfering in the real part, since it rescales the $Z$ boson amplitude itself.

\begin{figure}[ht]
\centering
\includegraphics[width=\textwidth]{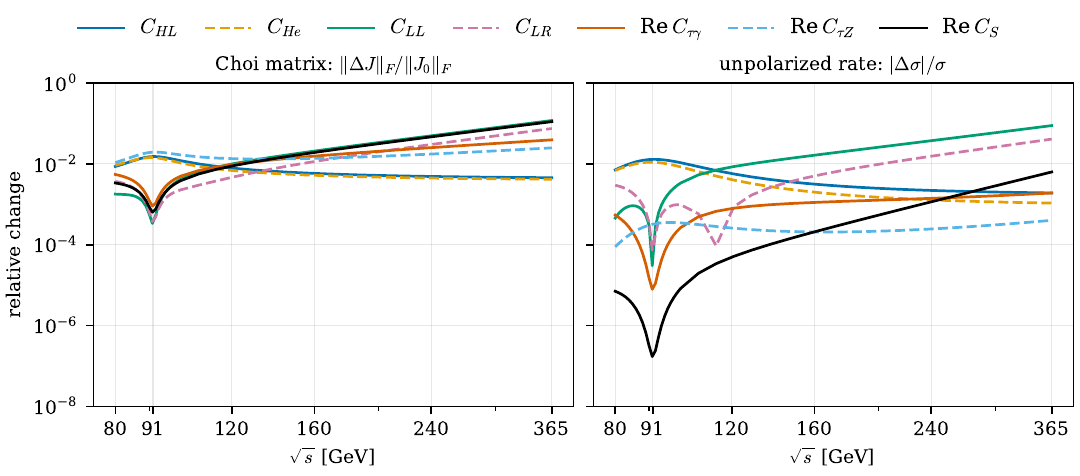}
\caption{Relative change of the Choi matrix (left, Frobenius norm) and of the unpolarized cross section (right) as functions of $\sqrt s$,
for $C=0.1$~TeV$^{-2}$ and $|\cos\Theta|<0.9$, including the quadratic terms. We use the fixed SM normalization, with the same fixed
constant $\sigma_N^{\rm SM}$ for the SM and the modified Choi matrices, and the ratios do not depend on its value. With the process
normalization the modified matrix would be divided by its own $\sigma_N$, and the rate change on the right would not appear in the Choi
matrix.}
\label{fig:smeftescan}
\end{figure}

Figure~\ref{fig:smeftescan} shows the energy dependence: the coupling shifts are largest near the pole and change the rate and the Choi
matrix by similar amounts. The contact terms grow as $s/\Lambda^2$, and since the SM amplitude is resonantly enhanced at the pole, their
relative effect on the Choi matrix is about two orders of magnitude larger at 240~GeV than at the pole. For the dipoles and the scalar
term, instead, the change of the rate is far smaller than that of the Choi matrix, and for $\mathrm{Re}\,C_S$ at the pole the difference
reaches three orders of magnitude.

\section{Entanglement and information content of the Choi matrix}
\label{sec:fixed}

The Choi matrices of Sections~\ref{sec:method} and~\ref{sec:taus} are averaged over the scattering angle. In this section we introduce two
nonlinear observables of the Choi matrix and discuss what an averaged matrix represents (Section~\ref{sec:observables}), compare the
entanglement of the averaged matrices with that of the pure maps at fixed angle (Section~\ref{sec:fixedent}), and quantify the information on
new-physics couplings (Section~\ref{sec:bsm-fixed}).

\subsection{Quantum observables of the Choi matrix}
\label{sec:observables}\label{sec:procent}

The entanglement of the Choi matrix across a bipartition $A|B$ of the four spins $e^-,e^+,\tau^-,\tau^+$ is quantified by the
negativity~\cite{Vidal:2002}
\begin{equation}
  \mathcal N_{A|B}(J)=\frac{\big\|J^{T_A}\big\|_1-\Tr J}{2}=\sum_{\lambda<0}|\lambda| ,
  \label{eq:negativity}
\end{equation}
the sum of the absolute values of the negative eigenvalues of the partial transpose on $A$. A separable matrix has a positive partial
transpose~\cite{Peres:1996}, so $\mathcal N_{A|B}>0$ proves entanglement. For unit trace and two four-dimensional parties it ranges from 0 to
$\frac32$. We use two cuts: $\mathcal N_{\rm in|out}$, between the beam and the $\tau$ spins, and $\mathcal N_{e^-\tau^-|e^+\tau^+}$, which vanishes if the
process acts independently on the two particle lines. A vanishing $\mathcal N_{\rm in|out}$ is necessary for the map to be entanglement breaking, i.e.\ of the form
\begin{equation}
  \Ix(\rin)=\sum_k\Tr\big(E_k\,\rin\big)\,\sigma_k ,
  \label{eq:eb}
\end{equation}
with positive operators $E_k$ and fixed states $\sigma_k$: a measurement of the beams followed, for each outcome $k$, by the
preparation of a state $\sigma_k$ of the $\tau$ pair~\cite{Horodecki:2003}. The condition is also sufficient when the Choi
matrix is supported on two and three dimensions~\cite{Horodecki:1996}. This is the case in the SM, where only the inputs
$\ket{\up\up}$ and $\ket{\dn\dn}$ contribute and the $\tau$ pair is in its spin triplet. We refer to the entanglement of the Choi matrix
across these cuts as \emph{process entanglement}, and we discuss its dependence on the scattering angle in
Section~\ref{sec:fixedent}. For the $\tau$-pair state for
unpolarized beams, $\rho_{\tau\tau}=\Tr_{\rm in}\Choi$, we use the concurrence~\cite{Wootters:1998}
$\mathcal C=\max(0,\lambda_1-\lambda_2-\lambda_3-\lambda_4)$, with $\lambda_i$ the decreasing square roots of the eigenvalues of
$\rho_{\tau\tau}(\sigma_y\otimes\sigma_y)\rho_{\tau\tau}^*(\sigma_y\otimes\sigma_y)$, and the polarization vector $\vec B^-$ of the $\tau^-$, defined as in Eq.~\eqref{eq:rho}, here for unpolarized beams,
$B^-_i=\Tr[\rho_{\tau\tau}(\sigma_i\otimes\one)]$. Notice that the polarization vector of the $\tau^+$ coincides with it, $\vec B^+=\vec B^-$,
whenever CP is conserved, as in the SM at tree level: the state of the pair is then symmetric under the exchange of the two $\tau$ spins,
which are expressed in the same triad.

The second observable is the quantum Fisher information~\cite{Helstrom:1976,Braunstein:1994}, which for a Choi matrix that depends on a coupling
$\epsilon$ measures the sensitivity of $\rho(\epsilon)=\Choi(\epsilon)/\Tr\Choi(\epsilon)$ to it,
\begin{equation}
  F_Q=2\sum_{k,l:\;p_k+p_l>0}\frac{\big|\bra k\,\partial_\epsilon\rho\,\ket l\big|^2}{p_k+p_l}\Bigg|_{\epsilon=0},\qquad \rho=\sum_kp_k\ketbra kk ,
  \label{eq:qfi}
\end{equation}
with $\partial_\epsilon\rho=(J_1-\rho\Tr J_1)/\Tr J_0$ by Eq.~\eqref{eq:smeftsplit}. It is the largest classical Fisher
information that any measurement can extract, and it does not increase under completely positive trace-preserving maps. Consequently, the quantum Fisher information of
$\rho_{\tau\tau}$ cannot exceed that of the Choi matrix. Since the latter is reconstructed rather than measured directly, $F_Q$ is an
intrinsic, basis-independent measure of how strongly the process changes with $\epsilon$, and with the process normalization it complements the information given by the total rate.

The Choi matrix contains no more data than the 16
rate-weighted states it is built from, but its entanglement is a joint, nonlinear property of all of them. The negativity $\mathcal N_{\rm in|out}$ has no counterpart in any output state: it requires the coherence blocks between $\ket{\up\up}$ and $\ket{\dn\dn}$, accessible only with transverse
polarization, and measures how much of that coherence the process transmits as entanglement. The two can even behave oppositely: in QED at high
energy the $\tau$ pair is separable at $\cos\Theta\to\pm1$, where $\mathcal N_{\rm in|out}=\frac12$, and maximally entangled at $\Theta=\pi/2$,
where $\mathcal N_{\rm in|out}\to0$ (Figure~\ref{fig:qedfixedent} and Section~\ref{sec:fixedent}). The same holds for the information on new physics: $\rho_{\tau\tau}$ carries all of $F_Q$ for the dipoles, but only a small part for $C_{HL}$ at 240~GeV and none for the scalar term (Section~\ref{sec:bsm-fixed}).

Finally, as anticipated in Section~\ref{sec:method}, the above quantities require us to distinguish between the physical
state of an ensemble of events and the \emph{fictitious states} obtained by averaging over the distribution of events~\cite{AfikdeNova:2022,Han:2026steer}.
Equation~\eqref{eq:rho} defines the state of a bin as a cross-section-weighted average, and the Choi matrix inherits this
structure. At a fixed scattering angle, $\Omega$, the process has a single Kraus operator $K(\Omega)$, the amplitude matrix
of Eq.~\eqref{eq:split}, so that
\begin{equation}
  \widetilde{\mathcal I}_\Omega=\frac{\ket{K(\Omega)}\!\rangle\langle\!\bra{K(\Omega)}}{\langle\!\langle K(\Omega)|K(\Omega)\rangle\!\rangle},
  \qquad
  \Choi=\int_x d\Omega\;w_x(\Omega)\,\widetilde{\mathcal I}_\Omega,
  \qquad
  w_x(\Omega)=\frac{1}{\sigma_N}\frac{d\sigma_N}{d\Omega},
  \label{eq:mixture}
\end{equation}
and the Choi matrix of a bin is a convex combination of pure ones. Since the output basis follows $\hat k$ and the transverse beam axes the production
plane, it is a positive, unit-trace matrix that is not the state of any ensemble, i.e.\ a fictitious state. In the following, unless a
bin is specified, the averaged matrix is that of the full phase space, i.e.\ of the whole range of the scattering angle, $-1\le\cos\Theta\le1$.
Linear quantities, including the interference terms $J_1$, are exact averages and agree with predictions integrated over the same bin in the same
bases. A rank larger than one measures the variation of $K(\Omega)$ across the bin and, since the negativity is convex,
entanglement of $\Choi$ certifies entanglement at some angle, but not conversely. Given that the weights $w_x$ also depend on $\epsilon$, the quantum
Fisher information is bounded by the information available if the angle of every event were known, including that of the angular
distribution~\cite{Alipour:2015},
\begin{equation}
  F_Q(\Choi)\le\int_xd\Omega\;w_x(\Omega)\Big[F_Q(\widetilde{\mathcal I}_\Omega)+\big(\partial_\epsilon\ln w_x(\Omega)\big)^2\Big].
  \label{eq:extconv}
\end{equation}
Experimentally, the physical maps can be accessed by using narrow bins, $|\cos\Theta-\cos\Theta_0|<\delta$, for which $\Choi=\widetilde{\mathcal I}_{\Theta_0}+\mathcal
O(\delta^2)$ with unchanged estimators, normalization and inversion, at a statistical cost proportional to $\delta$.

\subsection{Entanglement of the averaged and of the fixed-angle matrices}
\label{sec:fixedent}

\begin{figure}[tbp]
\centering
\includegraphics[width=\textwidth]{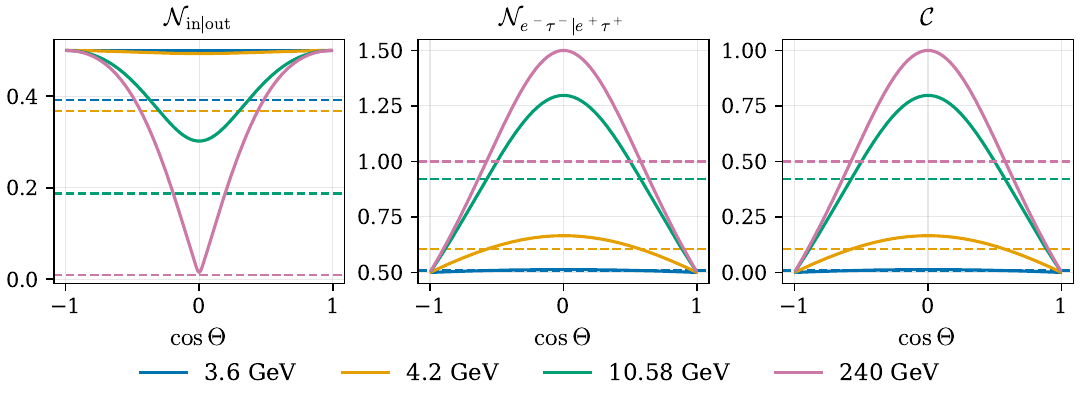}
\caption{QED: entanglement of the fixed-angle Choi matrix as a function of $\cos\Theta$ (solid), and of the averaged matrix (dashed, same
color). Left: negativity across input$|$output. Center: negativity across $e^-\tau^-|e^+\tau^+$. Right: concurrence of the $\tau$ pair for
unpolarized beams, $\Tr_{\rm in}\widetilde{\mathcal I}_\Theta$. We use the process normalization at each angle, and the curves for 3.6 and 4.2~GeV nearly coincide
in the left panel.}
\label{fig:qedfixedent}
\end{figure}

\begin{figure}[!htbp]
\centering
\includegraphics[width=0.72\textwidth]{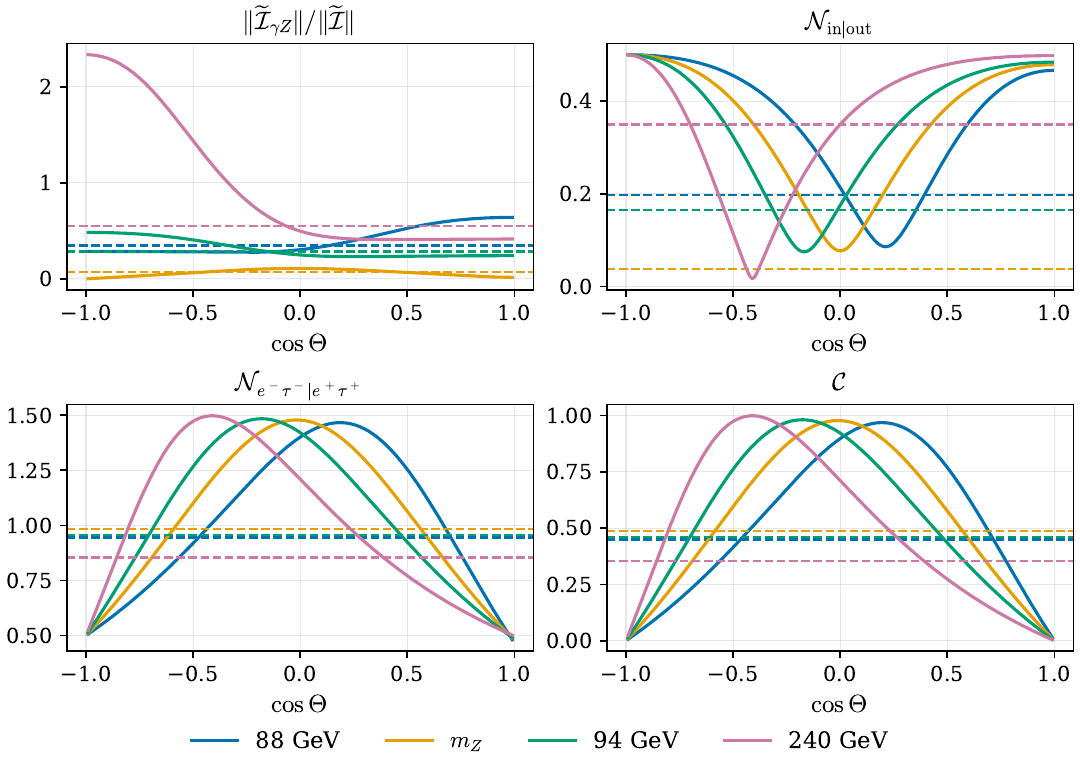}
\caption{Electroweak process: interference share and entanglement of the fixed-angle Choi matrix as functions of $\cos\Theta$ (solid), and of the
averaged matrix (dashed, same color). From top left: $\|\widetilde{\mathcal I}_{\gamma Z}\|/\|\widetilde{\mathcal I}\|$ (Frobenius norms,
independent of the normalization), negativity across input$|$output, negativity across $e^-\tau^-|e^+\tau^+$, and concurrence of the $\tau$ pair
for unpolarized beams, all with the process normalization at each angle.}
\label{fig:ewfixedent}
\end{figure}

At fixed scattering angle the Choi matrix describes a pure state of four qubits, and Figures~\ref{fig:qedfixedent} and~\ref{fig:ewfixedent} compare its entanglement with
that of the matrices of Section~\ref{sec:taus} averaged over the distribution of events. The relations among the entanglement measures of the pure state, in particular the sum rule, are derived in Ref.~\cite{ChoiShort}.

In QED only the beam states $\ket{\up\up}$ and $\ket{\dn\dn}$ contribute, and the $\tau$ pair is produced in its spin triplet. Hence the
averaged matrices of Figure~\ref{fig:qedchoi} are effectively states of a qubit and a qutrit, for which a positive partial transpose
across in$|$out is necessary and sufficient for separability~\cite{Horodecki:1996}. As a consequence, the averaged process is
entanglement breaking if and only if $\mathcal N_{\rm in|out}$ vanishes. With the
process normalization, $\mathcal N_{\rm in|out}$ falls from 0.39 near threshold to 0.009 at 240~GeV: the averaged process is not
entanglement breaking, but nearly so at high energy. With transverse beam axes fixed in the laboratory, the coherence block vanishes and
the matrix becomes separable at every energy, hence the entanglement of an averaged Choi matrix depends on the frame. The negativity
$\mathcal N_{e^-\tau^-|e^+\tau^+}$, instead, grows from 0.51 near threshold to 1 at high energy. The comparison with the fixed-angle
matrices of Figure~\ref{fig:qedfixedent} leads to the following observations.
\begin{itemize}[nosep]
  \item \emph{Fixed-angle entanglement.} For $\beta\to1$ the amplitude columns $k_\pm$ of Eq.~\eqref{eq:QEDamp} give
        \begin{equation}
          \mathcal N_{\rm in|out}(\widetilde{\mathcal I}_\Theta)=\frac{|\cos\Theta|}{1+\cos^2\Theta},\qquad
          \mathcal C\big(\Tr_{\rm in}\widetilde{\mathcal I}_\Theta\big)=\frac{\sin^2\Theta}{1+\cos^2\Theta},
          \label{eq:qedfixedent}
        \end{equation}
        up to corrections of order $\tilde m$, which are negligible for $\sqrt s\gg m_\tau$. At $\Theta=\pi/2$ both
        beam helicities produce the same maximally entangled $\tau$ pair. The state of the pair then carries no information on the
        beam state, which only determines the rate, and the process is  entanglement breaking. At $\cos\Theta=\pm1$, instead, the two beam helicities
        produce orthogonal product states, so that the coherence between them is fully transmitted and the $\tau$ pair produced by
        unpolarized beams is separable.
  \item \emph{The input--output cut is reduced most by the average.} Near threshold every $\widetilde{\mathcal I}_\Theta$ reaches the bound
        $\frac12$, against 0.39 for the averaged matrix. At 240~GeV the fixed-angle values have a rate-weighted mean of 0.375, against
        0.009 for the averaged matrix, hence the near entanglement breaking at high energy is an effect of the average.
  \item \emph{Particle cut and concurrence.} These reach $\frac32$ and 1 at $\Theta=\pi/2$ and high energy. Their values for the averaged matrix
        coincide with the rate-weighted means of the fixed-angle ones to better than 0.005, so that their reduction comes from the angles where the pair is
        less entangled, not from the change of basis.
\end{itemize}
In the electroweak process (Figure~\ref{fig:ewfixedent}) the same pattern holds, with the following differences.
\begin{itemize}[nosep]
  \item \emph{Forward--backward asymmetry.} The $Z$ boson couplings violate parity, and the angle at which $\mathcal N_{\rm in|out}$ is
        smallest and the concurrence largest moves from $\cos\Theta\simeq0.2$ below the pole to $-0.4$ at 240~GeV.
  \item \emph{Interference at fixed angle.} The share $\|\widetilde{\mathcal I}_{\gamma Z}\|/\|\widetilde{\mathcal I}\|$ depends strongly
        on the angle. At 240~GeV it ranges from 0.41 to 2.3 for $|\cos\Theta|<0.99$ and is largest in the backward direction, where the
        photon and $Z$ boson amplitudes partly cancel, against 0.55 obtained with the averaged matrix. 
  \item \emph{Entanglement.} The input--output negativity is again reduced most by the average, at the pole by an order of magnitude
        relative to the mean of the fixed-angle values, whereas the concurrence, close to 1 at fixed angle, takes values between
        0.35 and 0.49 for the averaged matrices at the four energies of Figure~\ref{fig:ewchoi}.
\end{itemize}

\subsection{New physics: binning and quantum Fisher information}
\label{sec:bsm-fixed}

Since $J_1$ is linear, the average does not bias it: $J_1$ of a bin is the rate-weighted integral of $J_1(\Theta)$, and Eq.~\eqref{eq:smeftsplit}
holds in every bin. The block selection rules come from helicity and hold at every angle, so the conclusions on the polarization settings needed
are unchanged. The patterns inside the blocks do change: $\|J_1(\Theta)\|/\|J_0(\Theta)\|$
varies by more than an order of magnitude around the value for the averaged matrix, so the relative changes of
Section~\ref{sec:smeft} are averages and at suitable angles the effect is several times larger. With a simple linear estimator, in which every entry has the same variance per event,
the classical Fisher information on a term $J_1$ is $S^2=\sum_b\|J_{1,b}\|^2/\sigma_{N,b}$ over bins $b$, which can only grow when a bin is split.
For the $\gamma$--$Z$ interference, four bins raise it by a factor 1.3--2.6 at the four energies of Figure~\ref{fig:ewchoi}, and for the new-physics coefficients ten
bins gain a factor from 1.1 ($C_{LL}$) to 3.0 ($C_{LR}$) at 240~GeV. The bins are of equal width in $\cos\Theta\in[-1,1]$, and the gain is relative to a single bin over the full range.

The quantum Fisher information answers the sharper question of how much information the average destroys (Table~\ref{tab:qfi}).
\begin{itemize}[nosep]
  \item \emph{The average loses almost nothing.} The quantum Fisher information $F_Q$ of the averaged matrix equals the bound of Eq.~\eqref{eq:extconv} to within 0.1\%, including the
        classical part from the angular distribution, for every coefficient of Table~\ref{tab:qfi} except $C_{LL}$ and $C_{LR}$ at the pole, where it
        reaches 0.93 and 0.95 of the bound. As a consequence, the binning gains of $S^2$ are a property of the simple estimator: an optimal analysis of the averaged
        matrix would reach the same sensitivity, and binning is a practical way to approach it with linear estimators.
  \item \emph{Process tomography versus $\tau$-pair state tomography.} The state $\rho_{\tau\tau}$ carries all of $F_Q$ for the dipoles at 240~GeV,  most of it for $C_{HL}$ at the pole and for $C_{LL}$ at 240~GeV, but only a small part for $C_{HL}$ and $C_{LR}$ at 240~GeV and none for the scalar term. At fixed
        angle its share is larger: the average removes from the $\tau$-pair state information that the Choi matrix keeps.
\end{itemize}

\begin{table}[ht]
\centering\small
\begin{tabular}{llcccc}
\toprule
structure & $\sqrt s$ & $\dfrac{F_Q(\text{averaged})}{\text{bound}}$ & classical share of bound & \multicolumn{2}{c}{$F_Q(\tau\tau)/F_Q(\text{Choi})$}\\
 & & & & averaged & fixed angle \\
\midrule
$C_{HL}$                          & 240~GeV & 1.000 & 0.26 & 0.17 & 0.72 \\
$\mathrm{Re}\,C_{\tau\gamma}$, $\mathrm{Im}\,C_{\tau\gamma}$ & 240~GeV & 1.000 & 0.00 & 1.00 & 1.00 \\
$\mathrm{Re}\,C_S$                & 240~GeV & 1.000 & 0.00 & 0    & 0    \\
$C_{LL}$                          & 240~GeV & 1.000 & 0.09 & 0.76 & 0.93 \\
$C_{LR}$                          & 240~GeV & 1.000 & 0.26 & 0.16 & 0.75 \\
\midrule
$C_{HL}$                          & 91.19~GeV & 0.999 & 0.01 & 0.99 & 0.99 \\
$\mathrm{Re}\,C_{\tau\gamma}$     & 91.19~GeV & 0.999 & 0.00 & 0.92 & 1.00 \\
$\mathrm{Im}\,C_{\tau Z}$         & 91.19~GeV & 1.000 & 0.00 & 0.92 & 1.00 \\
$\mathrm{Re}\,C_S$                & 91.19~GeV & 1.000 & 0.00 & 0    & 0    \\
$C_{LL}$ & 91.19~GeV & 0.929 & 0.00 & 0.15 & 0.22 \\
$C_{LR}$ & 91.19~GeV & 0.954 & 0.00 & 0.15 & 0.24 \\
\bottomrule
\end{tabular}
\caption{Quantum Fisher information with respect to each coefficient, at $\epsilon=0$, for the Choi matrix in the process normalization (unit trace). Third column: $F_Q$ of
the averaged matrix divided by the fixed-angle bound of Eq.~\eqref{eq:extconv}. Fourth column: share of that bound due to the classical
information in the angular distribution. Last two columns: $F_Q$ of the $\tau$-pair state for unpolarized beams, $\Tr_{\rm in}\Choi$, relative
to that of the Choi matrix, for the averaged matrix and for the fixed-angle ones, the latter as a mean with weight $w_x$. The ratios do not depend on the strength of the
coupling.}
\label{tab:qfi}
\end{table}

\section{Conclusions}
\label{sec:conclusions}

In this paper we have shown how to reconstruct the Choi matrix of $e^+e^-\to\tau^+\tau^-$, the complete description of the process as a
quantum map from the beam spins to the $\tau$ spins. The method combines the spin tomography of the $\tau$ pair~\cite{FM} with the process tomography of Ref.~\cite{ABEHS}: the state of the pair is measured for 16 beam polarizations, weighted
by its rate, and inverted linearly, block by block. We summarize here the main results.

The only choice in the reconstruction is the normalization: the process normalization gives a unit-trace matrix, suited to the study of a
single process as a quantum state, whereas the fixed SM normalization makes the dependence on new couplings exactly quadratic.

In QED the Choi matrix is known in closed form and has rank 3. In the electroweak process the $\gamma$--$Z$ interference is far more
visible in the Choi matrix than in the rate, near the pole by two orders of magnitude. Its imaginary part follows the $Z$ boson width, and
about half of it lies in the coherence blocks, which are reached only with transverse beam polarization.

The $\gamma$--$Z$ interference is also a template for new physics, which with the fixed SM normalization enters the Choi matrix exactly as
a polynomial of degree two in each coupling. Vector-like structures populate the blocks of the SM, scalar ones only the mixed blocks, and
dipoles enter the output coherences without the $m_\tau/\sqrt s$ suppression that they have in the rate, so that most of their
interference is invisible to the unpolarized rate.

These results use Choi matrices averaged over the scattering angle, which are fictitious states. For every linear statement the average
is exact and the fixed angle adds nothing: this holds for the reconstruction and its uncertainties, the tests of positivity and linearity,
the block structure and the selection rules, the interference terms, and the comparison with predictions in the same bin. As the quantum
Fisher information shows, the average also keeps almost all the information on new-physics couplings.

The fixed angle, instead, is needed for the nonlinear properties of the process: each map is then pure, and its entanglement takes its
true value, which the average can underestimate by more than an order of magnitude for the input--output cut. The fixed angle also shows
where the interference sits in the scattering angle and how much a binned analysis gains with linear estimators.

Process tomography goes beyond the state tomography of the $\tau$ pair, since the entanglement and the information of the Choi matrix
differ from those of the pair: the pair can be separable while the process is not entanglement breaking, and it carries no information on
a scalar contact term.

As a caveat, these results are idealized, and in the future we aim to carry out the analysis for realistic collider scenarios, for
example FCC-ee~\cite{FCCee:CDR}, including the detector response and the reconstruction of the $\tau$ leptons, initial-state radiation,
the beam-energy spread, the backgrounds, the correlations with the line-shape parameters of the $Z$ boson, and a statistical treatment
that accounts for the covariance of the reconstruction. Such a study must also establish which parts of the Choi matrix remain
accessible with the polarizations that the machine provides: at FCC-ee transverse polarization is planned for the beam-energy calibration
at the $Z$ pole and at the $W$-pair threshold, whereas longitudinal polarization is not part of the baseline design~\cite{FCCee:EPOL}.


\section*{Acknowledgments}
This work was supported by the Estonian Research Council grants TARISTU24-TK10, PRG1884, and by the CoE TK 202 ``Foundations of the Universe''.


\begin{appendices}

\section{Conventions}
\label{sec:conventions}

All spin quantities are expressed in the center-of-mass frame of the $\tau$ pair, with the axes of Ref.~\cite{QH}: one
right-handed triad $\{\hat r,\hat n,\hat k\}$ shared by $\tau^-$ and $\tau^+$. Here $\hat z$ is the
$e^+$ beam direction, $\hat k$ the $\tau^+$ direction, $\Theta$ the angle between them ($\cos\Theta=\hat z\cdot\hat k$),
$\hat n=\hat z\times\hat k/\sin\Theta$ and $\hat r=\hat n\times\hat k$. The angle $\phi$ is the azimuth of the production plane around the beam axis, measured about $+\hat z$. The transverse beam axes $x$ and $y$, from which the azimuth $\psi$ of a transverse beam polarization is measured (Section~\ref{sec:step1}), are the axes $\hat x'$ and $\hat y'$ of Appendix~\ref{app:qedcalc}, adapted to the quantization axis $\hat z'=-\hat z$ of the beam spins: $\hat y'=\hat n$ and $\hat x'=\hat y'\times\hat z'$. For laboratory axes with $(\hat x,\hat y,\hat z)$ right-handed and the production plane at $\phi=0$ in the $xz$ plane, $\hat x'=-\hat x$ and $\hat y'=\hat y$. The Pauli matrices are
$(\sigma_r,\sigma_n,\sigma_k)=(\sigma_x,\sigma_y,\sigma_z)$, and the tensor order is $(\tau^-,\tau^+)$.\footnote{Compared with Ref.~\cite{FM}, whose quantities we label FM,
the axis $\hat r$ is reversed, $\hat r_{\rm FM}=-\hat r$; the matrices of Ref.~\cite{FM} are written in the order $(n,r,k)$ instead of $(r,n,k)$, and the order of the factors is exchanged, so that $C=(C^{\rm FM})^T$ with the signs of
$B_r$, $C_{rn}$, $C_{nr}$, $C_{rk}$, $C_{kr}$ reversed.}

Both beam spins are quantized along the $e^-$ direction, as in Ref.~\cite{ABEHS}, so
$\ket{\up\up}=e^-_Re^+_L$ and $\ket{\dn\dn}=e^-_Le^+_R$. With massless electrons, a vector or axial-vector electron current couples only opposite
helicities of $e^-$ and $e^+$. Photon and $Z$ boson exchange are of this type, so in QED and in the electroweak theory at tree level only
these two inputs produce a $\tau$ pair, and the equal-helicity inputs $\ket{\up\dn},\ket{\dn\up}$ do not. New scalar or tensor
interactions can couple them (Section~\ref{sec:smeft}). The input basis is therefore the helicity basis of the beams. In the output, both
$\tau$ spins are quantized along $\hat k$: this is the helicity axis of the $\tau^+$ and minus that of the $\tau^-$, so the output states
$\ket{\up\up}$ and $\ket{\dn\dn}$ have opposite $\tau$ helicities and $\ket{\up\dn}$, $\ket{\dn\up}$ equal ones. The input and output spaces have
dimension $\din=d_{\rm out}=4$.\footnote{Two kinds of coherence appear below and should not be confused:
\emph{output coherences} are the off-diagonal entries of the $\tau$-pair state in the $\ket{mn}$ basis, i.e.\ the
transverse spin correlations ($C_{rr}$, $C_{nn}$, \dots), which come from the tomography alone.
\emph{Input coherences} are the off-diagonal Choi blocks $\Ix(\ketbra{\up\up}{\dn\dn})$ between beam helicity
states. They exist only in combinations of runs with transverse beam polarization, and they depend on the
relative weights of those runs.}

\section{Explicit computation of the QED Choi matrix}
\label{app:qedcalc}

This appendix gives the details of the computation summarized in Section~\ref{sec:qed-setup}: the kinematics, the spinors, the explicit
amplitudes of Eq.~\eqref{eq:MQED}, and the blocks of the Choi matrix of Eq.~\eqref{eq:QEDblocks}, at fixed angle and over the full phase space.
The QED Lagrangian for the two leptons is
\begin{equation}
  \mathcal L_{\rm QED}=\sum_{f=e,\tau}\bar\psi_f\big(i\gamma^\mu D_\mu-m_f\big)\psi_f-\frac14F_{\mu\nu}F^{\mu\nu},
  \qquad D_\mu=\partial_\mu+ieQ_fA_\mu ,
  \label{eq:LQED}
\end{equation}
with $F_{\mu\nu}=\partial_\mu A_\nu-\partial_\nu A_\mu$, where the interaction term gives the vertex $-ieQ_f\gamma^\mu$. In our conventions $e>0$ is the positron charge and $Q_e=Q_\tau=-1$.

We work in the center-of-mass frame, which at tree level is the $\tau$-pair frame, with the axes of Appendix~\ref{sec:conventions}:
\begin{equation}
  p_\pm=\frac{\sqrt s}2\,(1,\pm\hat z),\qquad
  k_\pm=\frac{\sqrt s}2\,(1,\pm\beta\hat k),\qquad
  \beta=\sqrt{1-\frac{4m_\tau^2}{s}},
\end{equation}
where $p_\mp$ and $k_\mp$ are the four-momenta of $e^\mp$ and $\tau^\mp$, $s=(p_-+p_+)^2$ is the squared center-of-mass energy, $\beta$ the
velocity of each $\tau$ in this frame, and $\Theta$, $\phi$ are the angles of Appendix~\ref{sec:conventions}. We use
$\tilde m\equiv\sqrt{1-\beta^2}=2m_\tau/\sqrt s$, the inverse Lorentz factor of the $\tau$ lepton, which controls the helicity-flip amplitudes. Below we
abbreviate $c_\Theta=\cos\Theta$ and $s_\Theta=\sin\Theta$.

We use the Dirac representation,
\begin{equation}
  u(p,\xi)=\begin{pmatrix}\sqrt{E+m}\,\xi\\ \bm\sigma\!\cdot\!\mathbf p\,\xi/\sqrt{E+m}\end{pmatrix},\qquad
  v(p,\xi)=i\gamma^2u(p,\xi)^*,
\end{equation}
with $E$, $\mathbf p$ and $m$ the energy, three-momentum and mass of the particle and $\bm\sigma$ the Pauli matrices. Here $\xi$ is a complex
two-component spinor, $\xi^\dagger\xi=1$, the spin state in the rest frame: for spin along a direction $\hat n$ it is the eigenvector of
$\hat n\cdot\bm\sigma$ with eigenvalue $+1$, and it is complex for transverse directions, e.g.\ $(1,i)/\sqrt2$ for spin along $y$. In
$v(p,\xi)=i\gamma^2u(p,\xi)^*$ the conjugation flips the two-component spinor inside $v$ (it contains $i\sigma_2\xi^*$), so that $\xi$ is the
physical spin state of the antiparticle.

Explicitly, the spinors are built in an auxiliary frame with $\hat z'$ along the $e^-$ momentum ($\hat z'=-\hat z$), $\hat y'=\hat n$, and the
$\tau^-$ in the $x'z'$ plane along $\hat k'=(\sin\Theta,0,\cos\Theta)$. With $E=\sqrt s/2$ and $|\mathbf k|=\beta E$,
\begin{equation}
\begin{aligned}
  u(p_-,\xi_i)&=\sqrt E\begin{pmatrix}\xi_i\\ \sigma_3\,\xi_i\end{pmatrix}, &
  v(p_+,\xi_j)&=i\gamma^2\Big[\sqrt E\begin{pmatrix}\xi_j\\ -\sigma_3\,\xi_j\end{pmatrix}\Big]^*,\\
  u(k_-,\xi_{m})&=\begin{pmatrix}\sqrt{E+m_\tau}\,\xi_{m}\\ \beta E\,(\bm\sigma\!\cdot\!\hat k')\,\xi_{m}/\sqrt{E+m_\tau}\end{pmatrix}, &
  v(k_+,\xi_{n})&=i\gamma^2\begin{pmatrix}\sqrt{E+m_\tau}\,\xi_{n}\\ -\beta E\,(\bm\sigma\!\cdot\!\hat k')\,\xi_{n}/\sqrt{E+m_\tau}\end{pmatrix}^{\!*},
\end{aligned}
\label{eq:spinors}
\end{equation}
with the two-component spinors
\begin{equation}
\begin{gathered}
  \text{beams:}\quad\xi_\up=\begin{pmatrix}1\\0\end{pmatrix},\quad\xi_\dn=\begin{pmatrix}0\\1\end{pmatrix};\\
  \tau^\mp:\quad\xi_{m}=e^{-i(\Theta+\pi)\sigma_2/2}\,\xi_{m}^{(0)},\qquad
  \xi_\up=\begin{pmatrix}-\sin\frac\Theta2\\ \cos\frac\Theta2\end{pmatrix},\quad
  \xi_\dn=\begin{pmatrix}-\cos\frac\Theta2\\ -\sin\frac\Theta2\end{pmatrix},
\end{gathered}
  \label{eq:xi}
\end{equation}
where $\xi^{(0)}_{m}$ are the beam spinors. This construction reproduces the conventions of Appendix~\ref{sec:conventions}: since $\hat z'=-\hat z$ and
$\hat k'=-\hat k$, the angle between $\hat z'$ and $\hat k'$ is $\Theta$ and $\hat n=\hat z\times\hat k/\sin\Theta=\hat y'$. The rotation by
$\Theta+\pi$ about $\hat n$ takes $\hat z'$ to $\hat k$ and $\hat x'$ to $\hat r$, so the $\tau$ spinors are the eigenstates of $\sigma_k$ in the triad
$\{\hat r,\hat n,\hat k\}$, and the beam spinors are quantized along the $e^-$ direction, with the transverse beam axes $\hat x'$ and
$\hat y'=\hat n$. The $\tau$ basis is obtained from the standard one by this fixed rotation, which also fixes its phases, and these matter because the
off-diagonal Choi blocks depend on relative phases. The transverse beam axes may also be
taken fixed in the laboratory instead of tied to the production plane (see Eq.~\eqref{eq:azimuth} and the discussion around it), and the amplitudes
above are those at $\phi=0$. Helicity amplitudes written with $\phi$-dependent phases, for instance with $\tau$ spin axes fixed in the laboratory, differ from
them only by phases of the $\tau$ and beam spin states, which change no modulus and no entanglement measure.

Writing the amplitudes as a $4\times4$ matrix, with rows labeled by the $\tau^-\tau^+$ spins and columns by the $e^-e^+$ spins, both in the order
$(\up\up,\up\dn,\dn\up,\dn\dn)$,
\begin{equation}
  \mathcal M=-e^2\begin{pmatrix}k_+&0&0&k_-\end{pmatrix},\qquad
  k_+=\begin{pmatrix}1-c_\Theta\\ \tilde m s_\Theta\\ \tilde m s_\Theta\\ 1+c_\Theta\end{pmatrix},\qquad
  k_-=\begin{pmatrix}1+c_\Theta\\ -\tilde m s_\Theta\\ -\tilde m s_\Theta\\ 1-c_\Theta\end{pmatrix},
  \label{eq:QEDamp}
\end{equation}
with $\tilde m=2m_\tau/\sqrt s$, where the two middle columns vanish by helicity conservation. The entries with equal
$\tau$ spins along $\hat k$ ($\up\up$ and $\dn\dn$ in the output, i.e.\ opposite $\tau$ helicities) do not depend on $\beta$, while the entries with
opposite spins ($\up\dn$ and $\dn\up$) require a helicity flip, are proportional to $\tilde m$ and vanish for massless $\tau$ leptons. The two columns are related at every
phase-space point by a fixed orthogonal matrix, $k_-=Pk_+$ with $P_{14}=P_{41}=1$, $P_{22}=P_{33}=-1$ and all other entries zero, which
reflects parity conservation in QED.

Inserting Eq.~\eqref{eq:QEDamp} into Eq.~\eqref{eq:QEDblocks} with the normalization $\mathcal N=\sigma_N$ of Eq.~\eqref{eq:sigmaN} (process normalization), only the blocks within
$\{\up\up,\dn\dn\}$ are nonzero, as in Figure~\ref{fig:choiblocks}:
\begin{equation}
\begin{gathered}
  \frac{d\,\Ix(\ketbra{\up\up}{\up\up})}{d\Omega}=f\,k_+k_+^T,\qquad
  \frac{d\,\Ix(\ketbra{\dn\dn}{\dn\dn})}{d\Omega}=f\,k_-k_-^T,\qquad
  \frac{d\,\Ix(\ketbra{\up\up}{\dn\dn})}{d\Omega}=f\,k_+k_-^T,\\
  f=\frac{3}{8\pi(3-\beta^2)},
\end{gathered}
\label{eq:QEDdiff}
\end{equation}
with $\Ix(\ketbra{\dn\dn}{\up\up})$ the adjoint of the last. Explicitly,
\begin{equation}
\begin{aligned}
  k_+k_+^T&=\begin{pmatrix}(1-c_\Theta)^2&(1-c_\Theta)\tilde m s_\Theta&(1-c_\Theta)\tilde m s_\Theta&1-c_\Theta^2\\ (1-c_\Theta)\tilde m s_\Theta&\tilde m^2s_\Theta^2&\tilde m^2s_\Theta^2&(1+c_\Theta)\tilde m s_\Theta\\ (1-c_\Theta)\tilde m s_\Theta&\tilde m^2s_\Theta^2&\tilde m^2s_\Theta^2&(1+c_\Theta)\tilde m s_\Theta\\ 1-c_\Theta^2&(1+c_\Theta)\tilde m s_\Theta&(1+c_\Theta)\tilde m s_\Theta&(1+c_\Theta)^2\end{pmatrix},\\[4pt]
  k_+k_-^T&=\begin{pmatrix}1-c_\Theta^2&-(1-c_\Theta)\tilde m s_\Theta&-(1-c_\Theta)\tilde m s_\Theta&(1-c_\Theta)^2\\ (1+c_\Theta)\tilde m s_\Theta&-\tilde m^2s_\Theta^2&-\tilde m^2s_\Theta^2&(1-c_\Theta)\tilde m s_\Theta\\ (1+c_\Theta)\tilde m s_\Theta&-\tilde m^2s_\Theta^2&-\tilde m^2s_\Theta^2&(1-c_\Theta)\tilde m s_\Theta\\ (1+c_\Theta)^2&-(1+c_\Theta)\tilde m s_\Theta&-(1+c_\Theta)\tilde m s_\Theta&1-c_\Theta^2\end{pmatrix},
\end{aligned}
\end{equation}
and $k_-k_-^T$ is obtained from $k_+k_+^T$ by $c_\Theta\to-c_\Theta$ and $\tilde m\to-\tilde m$.
These are the QED counterparts of the matrices of Ref.~\cite{ABEHS} for $t\bar t$. Here every coefficient is fixed, and the only parameter is the
$\tau$ velocity. With transverse beam axes fixed in the laboratory, the coherence block acquires the factor $e^{\pm2i\phi}$ of Eq.~\eqref{eq:azimuth}.

Integrating over the solid angle gives the map blocks in closed form, again with $\mathcal N=\sigma_N$ (process normalization), now the unpolarized cross section
over the full phase space,
\begin{equation}
\begin{aligned}
  \Ix(\ketbra{\up\up}{\up\up})&=\frac{3}{4(3-\beta^2)}\begin{pmatrix}\frac83&h&h&\frac43\\ h&g&g&h\\ h&g&g&h\\ \frac43&h&h&\frac83\end{pmatrix},\\
  \Ix(\ketbra{\up\up}{\dn\dn})&=\frac{3}{4(3-\beta^2)}\begin{pmatrix}\frac43&-h&-h&\frac83\\ h&-g&-g&h\\ h&-g&-g&h\\ \frac83&-h&-h&\frac43\end{pmatrix},
\end{aligned}
\label{eq:QEDfull}
\end{equation}
with $h=\pi\tilde m/2$ and $g=4\tilde m^2/3$. The block $\Ix(\ketbra{\dn\dn}{\dn\dn})$ follows from the first by $h\to-h$. The Choi matrix is assembled with
Eq.~\eqref{eq:choidef}. Three checks follow directly, and the first is the unpolarized cross section,
$\sigma_N=\frac12\sigma_{\rm pt}\,\beta(3-\beta^2)$, with $\sigma_{\rm pt}=4\pi\alpha^2/3s$ and $\alpha=e^2/4\pi$, the standard QED result. Second, the
effect operator of the instrument, $E_x=4(\Tr_{\rm out}\Choi)^T$, whose expectation value in a beam state is the production rate for that state relative to $\mathcal N$, restricted to $\{\up\up,\dn\dn\}$ and with the process normalization, is
\begin{equation}
  E=\begin{pmatrix}2&\dfrac{2\beta^2}{3-\beta^2}\\[6pt]\dfrac{2\beta^2}{3-\beta^2}&2\end{pmatrix}:
\end{equation}
the diagonal is 2 because QED does not distinguish the two beam helicities and, with the process normalization, the unpolarized rate is the unit (the rate for
$\ket{\up\up}$ alone is twice the average over the four beam states, two of which do not produce $\tau$ pairs), and the off-diagonal entry is the dependence of the rate on transverse beam polarization. The third check, the $\tau$-pair spin correlations for unpolarized beams, is Eq.~\eqref{eq:qedcorr}.

\section{Uncertainties of the reconstructed Choi matrix}
\label{app:compact}\label{sec:estimation}

\subsection{Pauli-basis form of the inversion}
The uncertainties are most easily propagated in the Pauli basis. For the input set $\{+,-,x,y\}$ of Section~\ref{sec:step3} with one polarization degree per beam,
each Pauli matrix is a fixed combination of the prepared states, $\sigma_\mu=\sum_ac^a_\mu(q)\,\eta(q,a)$, with, in the order $(+,-,x,y)$,
\begin{equation}
  c_0=(1,1,0,0),\qquad c_z=\tfrac1q(1,-1,0,0),\qquad c_x=\tfrac1q(-1,-1,2,0),\qquad c_y=\tfrac1q(-1,-1,0,2),
  \label{eq:pauliid}
\end{equation}
and $q\to\bar q$ for the positron. Writing each estimated run output as $\hat\varrho_x^{(a,b)}=\frac14\sum_\alpha \hat r^{(a,b)}_\alpha P_\alpha$, with $P_\alpha$ the output Pauli
strings, linearity gives the estimated Choi matrix as
\begin{equation}
  \hat{\widetilde{\mathcal I}}_x=\frac1{64}\sum_{\alpha,\beta}\hat T_{\alpha\beta}\,P_\beta^T\otimes P_\alpha,
  \qquad
  \hat T_{\alpha(\mu\nu)}=\sum_{a,b}c^a_\mu(q)\,c^b_\nu(\bar q)\,\hat r^{(a,b)}_\alpha,
  \label{eq:choipauli}
\end{equation}
where $P_\beta=\sigma_\mu\otimes\sigma_\nu$ runs over the input Pauli products. The estimated Choi matrix is thus a fixed, real linear combination of the run
coefficients $\hat r^{(a,b)}_\alpha$. The same relation without hats holds for the true quantities.

\subsection{Statistical uncertainties}
In each run the state tomography gives the measured cross section $\hat\sigma_x=N_x/(\mathcal L\epsilon\,\mathrm{BR}^2)$, with $N_x$ the number of selected events, and the spin coefficients
$\hat b_\alpha=(\hat B^\pm_i,\hat C_{ij})=\frac1{N_x}\sum_ew_{e\alpha}$ as averages of the single-event estimators $w_{e\alpha}$ of Eq.~\eqref{eq:moments}, so that
$\hat r_\alpha=(\hat\sigma_x/\mathcal N)\,\hat b_\alpha$ with $\hat b_0=1$. The count and the averages are independent at leading order, and
\begin{equation}
  \mathrm{Cov}(\hat r_\alpha,\hat r_{\alpha'})=\Big(\frac{\sigma_x}{\mathcal N}\Big)^2\Big[\frac{\mathbb E[w_\alpha w_{\alpha'}]-b_\alpha b_{\alpha'}}{N_x}+\frac{b_\alpha b_{\alpha'}}{N_x}\Big],
  \label{eq:covr}
\end{equation}
which for $|\kappa_\pm|=1$ gives $\mathrm{Var}(\hat B_i)\simeq3/N_x$ and $\mathrm{Var}(\hat C_{ij})\simeq9/N_x$. Here $\mathcal N$ is treated as a fixed
constant, whereas the process normalization, where $\sigma_N$ is itself measured, is discussed in Section~\ref{app:syst}. Equivalently, the covariance of the rate-weighted states $\hat R_x$ of
Eq.~\eqref{eq:R} is the sum over events of products of weights. Runs are independent, and the coefficients $c^a_\mu$ are real, so, with $\beta=(\mu\nu)$ and $\beta'=(\mu'\nu')$,
\begin{equation}
  \mathrm{Cov}(\hat T_{\alpha\beta},\hat T_{\alpha'\beta'})=\sum_{a,b}c^a_\mu c^b_\nu\,c^a_{\mu'}c^b_{\nu'}\,\mathrm{Cov}\big(\hat r^{(a,b)}_\alpha,\hat r^{(a,b)}_{\alpha'}\big).
  \label{eq:covT}
\end{equation}
Any entry of the estimated Choi matrix is a fixed linear function of the $\hat T_{\alpha\beta}$ through Eq.~\eqref{eq:choipauli}, and its variance follows directly. Since $c_\mu\propto1/q$ for
$\mu\ne0$, each non-identity Pauli index on a beam amplifies the error. With $q=0.8$, $\bar q=0.3$ and equal statistics per run, the
amplification ranges from about 2 for $\one\otimes\one$ to about 25 for $\sigma_x\otimes\sigma_x$. The two-beam coherences, which include the SM coherence
block, are therefore the most expensive, with errors scaling as $1/(q\bar q)$.

\subsection{Systematic uncertainties and nonlinear quantities}
\label{app:syst}
A relative error on $q$ shifts all coefficients with a non-identity electron index by $-\delta q/q$, fully correlated, and similarly for $\bar q$. Relative
luminosities rescale whole runs, whereas the normalization is a common factor, best applied at the end with the delta method. With the process normalization this matters, since
$\hat\sigma_N$ is estimated from runs that also enter the numerators, which correlates it with every entry. The amplification factors quoted above
do not depend on the normalization. Eigenvalues, negativities and other nonlinear functions of the Choi matrix need
pseudo-experiments or bootstrap resampling~\cite{Efron:1993}. In particular, a Choi matrix with zero eigenvalues, as in the SM, is
reconstructed with a negative smallest eigenvalue almost always, so the positivity test must be calibrated with pseudo-experiments generated under
the completely positive hypothesis.


\end{appendices}


\bibliographystyle{JHEP}
\bibliography{bib}

\end{document}